\documentclass[12pt,a4paper,reqno]{amsart}
\newif\ifshowtext\showtexttrue

\usepackage[foot]{amsaddr}
\AddToHook{cmd/@setemails/before}{\raggedright}
\usepackage[margin=1in,footskip=0.5in]{geometry}
\usepackage[fixamsmath,disallowspaces]{mathtools}
\usepackage{amsfonts,amssymb,amsthm,bm,mathrsfs}
\usepackage{fixmath}

\usepackage[english]{babel}
\usepackage{helvet}
\usepackage{graphicx}
\usepackage{xcolor}
\usepackage{caption}
\usepackage{subcaption}
\usepackage{multirow}
\usepackage{enumitem}
\usepackage{booktabs}
\usepackage{array,longtable}
\usepackage{multicol}
\usepackage{float}

\usepackage{algorithm}
\usepackage{algpseudocode}
\usepackage{tikz}
\usepackage{tikz-cd}
\usepackage{todonotes}

\theoremstyle{definition}
\newtheorem{definition}{Definition}
\newtheorem{remark}{Remark}
\newtheorem{example}{Example}
\theoremstyle{plain}

\newtheorem{theorem}{Theorem}
\newtheorem{lemma}[theorem]{Lemma}
\newtheorem{corollary}[theorem]{Corollary}
\newtheorem{proposition}[theorem]{Proposition}
\newtheorem{claim}{Claim}

\newcommand{\eps}{\epsilon}

\newcommand{\SE}{\mathrm{SE(3)}}

\newcommand{\PP}{\mathbb P}
\newcommand{\CC}{\mathbb C}
\newcommand{\ZZ}{\mathbb Z}
\newcommand{\DHH}{\mathbb D\mathbb H}
\newcommand{\HH}{\mathbb H}

\newcommand{\ii}{\mathbf i}
\newcommand{\jj}{\mathbf j}
\newcommand{\kk}{\mathbf k}
\newcommand{\RR}{\mathbb R}
\newcommand{\DD}{\mathbb D}

\usepackage[mathlines]{lineno}
\newif\ifshowlines
\showlinesfalse  
\usepackage{hyperref}
\hypersetup{
colorlinks=true
,breaklinks=true
,urlcolor=black
,linkcolor=red
,bookmarksopen=false
,citecolor=mediumblue
,anchorcolor=mediumblue
}
\usepackage{color,svgcolor}
\usepackage[numbers,square,sort&compress]{natbib} 
\def\citeP{\citep*} 

\begin{document} 
\raggedbottom

\title{Algebraic Conditions for the Mobility of
$P4R$ and $C4R$ Linkages Using Bond Theory}

\author{Runze Liu$^{a,b}$} 

\author{Yifan Li$^{a,b}$} 

\author{Zijia Li$^{a,b}$} 

\author{Zhi-Hong Yang$^{c}$} 

\address{$^a$%
State Key Laboratory of Mathematical Sciences, 
Academy of Mathematics and Systems Science, 
Chinese Academy of Sciences, Beijing
100190, China}
\address{$^b$%
School of Mathematical Sciences, University of Chinese
Academy of Sciences, 
Beijing 100049, China
}

\address{$^c$%
School of Mathematics and Statistics, Central South University,
Changsha, Hunan 410083, China}
\thanks{Zhi-Hong Yang is the corresponding author.}

\renewcommand{\emailaddrname}{Email addresses}
\email{liurunze@amss.ac.cn}
\email{liyifan@amss.ac.cn}
\email{lizijia@amss.ac.cn}
\email{yangzhihong@csu.edu.cn}



\begin{abstract}
\ifshowlines\internallinenumbers\fi
We use dual quaternions and bond theory to study the mobility
of closed linkages with revolute ($R$), prismatic ($P$),
and cylindrical ($C$) joints.
For fully active $P4R$ linkages, we derive necessary and
sufficient geometric conditions for mobility one, determine
the corresponding bond diagram, and present a construction
algorithm.
For $P5R$ linkages with an active prismatic joint, we derive
necessary conditions on the prismatic direction and the
parallelism of consecutive revolute axes.
By decomposing the cylindrical joint into a revolute joint
and a prismatic joint, we prove that a $C4R$ linkage with
nonconstant cylindrical translation has at least one pair
of parallel adjacent joint axes.
We classify fully active $C4R$ linkages into three cases
according to the parallelism of adjacent joint axes.
When exactly one pair of adjacent joint axes is parallel,
the corresponding $P5R$ linkage consists of a planar $PRR$
subchain and a spherical or Bennett $RRR$ subchain.
We also derive sufficient conditions for mobility in
several cases and present a new construction of $C4R$
linkages with a planar $PRR$ subchain and a Bennett
$RRR$ subchain.
\end{abstract}

\maketitle 
\vspace{-1ex}
\ifshowlines\linenumbers\fi

\bigskip
\section{Introduction}
\label{sec:introduction}

A central problem in spatial kinematics is to determine the
arrangements of joint axes for which a closed linkage has positive
mobility. We use dual quaternions and bond theory to study $P4R$,
$P5R$, and $C4R$ linkages. A mobile linkage may have fixed joints.
We call a motion on a real analytic branch of the configuration set
\emph{fully active} if every joint parameter is nonconstant along the
motion.  We call a linkage \emph{fully active} if it admits a fully
active motion.

Delassus classified mobile four-bar linkages with revolute,
prismatic, or helical joints \citeP{Delassus1922}.
Pamidi, Soni, and Dukkipati derived existence criteria for several
types of overconstrained five-bar linkages
\citeP{Pamidi1973NecessaryAS}. Baker studied five-bar linkages
with parallel adjacent joint axes
\citeP{Baker1978ParallelI,Baker1978ParallelII}.

Bond theory was introduced in \citeP{HSS13Bonds}, which also
contains an alternative proof of Karger's classification
of overconstrained closed $5R$ linkages \citeP{Karger1998ClassificationO5}.
A \emph{bond} is a point
in the complex Zariski closure of the real configuration set
at which the product of the dual quaternions representing the
joint motions vanishes. Bond connections constrain the geometry
of the joint axes. For $6R$ linkages, bond theory has been
used to study the genus of configuration curves
\citeP{HegedusLiSchichoSchroecker2015BondsII} and to derive
necessary conditions for mobility in terms of the
Denavit--Hartenberg parameters \citeP{LiSchicho2015DH}.

Ahmadinezhad, Li, and Schicho extended bond theory to linkages
with prismatic joints. In a fully active $P4R$ linkage, the
first two revolute axes following the $P$-joint are parallel,
as are the last two. If the two pairs have different directions,
the linkage has mobility one
\citeP[Lemma~5 and Theorem~6]{ALS15}.

Li constructed a family of $P5R$ linkages by combining a $P4R$
linkage and a Goldberg $5R$ linkage along a common $2R$ subchain
with nonparallel axes and removing the common subchain
\citeP[Section~4]{Li2022P5R}. In Li's construction, the prismatic
direction lies along an angle bisector of the directions of the
two shared axes.

A $C4R$ linkage can be viewed as a $P5R$ linkage by decomposing
the cylindrical joint into an $R$-joint and a $P$-joint with
translation direction parallel to the revolute axis.
In the $P5R$ linkages described in
\citeP[Tables~4a and~4b]{MR94}, combining the $P$-joint with
an adjacent parallel $R$-joint yields $C4R$ linkages with a
planar $PRR$ subchain and a Bennett $RRR$ subchain.
Siegele and Pfurner constructed a $C4R$ linkage by factoring
a motion polynomial representing a vertical Darboux motion
\citeP{SiegelePfurner2023Darboux}.

Our main contributions are as follows.

I.\enspace A mobility criterion and the bond diagram for
$P4R$ linkages.
Let $L=(h_1,\ldots,h_5)$ be a $P4R$ linkage with $P$-joint
$h_1$. Assume that $h_2\parallel h_3$, $h_4\parallel h_5$,
and $h_3\nparallel h_4$, with distinct axes in each parallel
pair. We prove that two geometric conditions are necessary
and sufficient for full activity and mobility one.
The prismatic direction lies along an angle bisector of the
directions of $h_2$ and $h_5$. A half-turn about the prismatic
direction maps the shortest vector from $h_2$ to $h_3$ onto
the shortest vector from $h_4$ to $h_5$.
We also determine the bond diagram and give an algorithm
for constructing $P4R$ linkages satisfying both geometric
conditions.

II.\enspace Necessary conditions for $P5R$ linkages.
Let $(h_1,\ldots,h_6)$ be a $P5R$ linkage with an active
$P$-joint $h_1$.
If no two consecutive $R$-joints have parallel axes, a half-turn
about the prismatic direction maps the direction of $h_2$ to
that of $h_6$ up to sign. If $h_6\parallel h_1\parallel h_2$,
at least two pairs of consecutive $R$-joints have parallel axes.

III.\enspace Three cases for fully active $C4R$ linkages.
We prove that nonconstant cylindrical translation requires
at least one pair of parallel adjacent axes. Up to equivalence,
fully active $C4R$ linkages fall into three cases.
In two cases, the axes form two blocks of consecutive
parallel axes, one of size three and one of size two.
The two blocks have different directions. The cylindrical
axis belongs to the block of three in one case and to
the block of two in the other.
In the remaining case, exactly one adjacent pair is parallel.
After suitable relabeling, the corresponding $P5R$ linkage
consists of a planar $PRR$ subchain and a spherical or Bennett
$RRR$ subchain.

IV.\enspace A sufficient condition for $P5R$ and $C4R$ mobility.
A closed $P5R$ linkage consisting of a planar $PRR$ subchain and a
spherical $RRR$ subchain has positive mobility if the six
joint dual quaternions span a five-dimensional real vector
space. The same condition suffices for $C4R$ linkages in the
planar--spherical case and in both cases with two blocks of
parallel axes.

V.\enspace A new construction of planar--Bennett $C4R$ linkages.
We combine a special Goldberg $5R$ linkage and a planar $P4R$
linkage of mobility two along a common $2R$ subchain with
parallel axes. The prismatic direction is perpendicular to
the shared axes. Removing the common subchain yields a $P5R$
linkage. When the prismatic direction is also parallel to
an adjacent revolute axis, combining the two adjacent joints
yields a $C4R$ linkage with a planar $PRR$ subchain and a
Bennett $RRR$ subchain.

\section{Preliminaries}\label{sec:preliminaries}

\subsection{Dual quaternions and linkages}

Let $\RR$ be the real number field, let $\DD=\RR+\eps \RR$ be
the ring of dual numbers with $\eps^2=0$, and let $\HH$ be the
ring of quaternions:
\[
\HH = \{a_0 + a_1 \ii + a_2\jj + a_3\kk \mid 
a_0, a_1, a_2, a_3 \in \RR, \
\ii^2 = \jj^2 = \kk^2 = \ii \jj \kk = -1 \}.
\]
For a quaternion $p = a_0 + a_1 \ii + a_2\jj + a_3\kk$, we call $a_0$
the scalar part of $p$ and $ a_1 \ii + a_2\jj + a_3\kk$ the vectorial
part of $p$. The conjugate of $p$ is
\[
\bar{p} = a_0 - a_1 \ii - a_2 \jj - a_3 \kk.
\]
Let $\DHH$ be the ring of dual quaternions:
\[
\DHH = \{ h = p + \eps q \mid p, q\in \HH\}.
\]
For a dual quaternion $h=p+\eps q$, we call $p$ the primal
part of $h$ and $q$ the dual part of $h$.
The conjugate of $h$ is 
$
\bar{h} = \bar{p} + \eps \bar{q}.
$
The norm of $h$ is $N(h) = h\bar{h}$.

Throughout the paper, $\PP^n$ denotes real projective
$n$-space, and $\PP^n_\CC$ denotes complex projective
$n$-space.
Let $\SE$ be the group of direct Euclidean displacements.
Since $\DHH$ is an eight-dimensional real vector space, its
projectivization is the real projective space $\PP^7$. 
A point of $\PP^7$ can be represented by a nonzero dual quaternion
$h=p+\eps q$, where $p,q\in\HH$ are the primal and dual parts,
respectively. The Study quadric $S\subset\PP^7$ is defined by the
homogeneous quadratic equation
\[
p\bar q+q\bar p=0.
\]
The exceptional three-space $E\subset S$ is represented by the nonzero
dual quaternions with zero primal part.
Thus, a dual quaternion $h$ represents a point of $S\setminus E$
if and only if $N(h)\in \RR\setminus \{0\}$. 
There is a group isomorphism from $S\setminus E$ to $\SE$
that sends $h=p+\eps q $ to the map
\[
\phi : \RR^3 \to \RR^3, \quad x \mapsto \frac{p x \overline{p} + p
\overline{q} - q \overline{p}}{p \overline{p}} ,
\]
where the point
$x=(x_1,x_2,x_3) \in \RR^3$ is identified with the quaternion
$x = 1 +x_1\ii+x_2\jj+x_3\kk$. We refer to
\citeP[Section 2.4]{HS10} and the references therein.

A revolute joint is represented by a pure vectorial dual quaternion
$h\in \DHH$ satisfying $h\bar{h} = -h^2 = 1$. Rotations about the
axis of $h$ are represented by $m_R = t-h$ with $t\in \PP^1$. 
More precisely, for a parameter $t = [u : v]\in\PP^1$ with $v\ne 0$, a rotation
about $h$ with angle $2\,\text{arccot}(u/v)$ corresponds to $m_R = u - v
h$, and the parameter $[1:0]$ gives the identity rotation. 

A prismatic joint with unit direction $p$ is represented by
$h=\eps p$, where $p$ is a pure vectorial quaternion satisfying
$p\bar{p}=-p^2=1$. The translations along the axis of $p$ are
represented by $m_p = t-h = t-\eps p$ with $t\in
\PP^1$ and $t\ne [0:1]$.

A cylindrical joint allows rotation about an axis and translation
along that axis. We represent it by two consecutive joints:
$ h_0 = p+\eps q $ and $ \ h_1 = \eps p $ with $ \ h_0^2 = p^2
= -1 $, corresponding to its revolute and prismatic parts. The motion
of the cylindrical joint is parametrized by $ m_C=(t_0-h_0)(t_1-h_1).$
The parameters $t_0$ and $t_1$ are
independent, and the two factors commute: $ (t_0-h_0)(t_1-h_1) = 
(t_1-h_1)(t_0-h_0)$.

A closed-chain linkage with $n$ joints is represented by a cyclic 
sequence $L=(h_1,\ldots,h_n)$ where $h_1,\ldots,h_n$ are dual
quaternions and $h_{kn+i}=h_i$ for $k\in\ZZ$.
The closure condition is
\begin{equation}
\label{eq:closure_condition}
m_1m_2\cdots m_n = (t_1 - h_1) (t_2 - h_2) \cdots (t_n - h_n) \equiv 1,
\end{equation}
where the symbol $\equiv$ stands for projective equivalence.

\begin{definition}[Configuration set]
\label{def:configuration_set}
The \emph{configuration set} $K$ of a closed linkage $L=(h_1,\ldots,h_n)$ is the set of all
$n$-tuples $(t_1,\ldots,t_n)\in(\PP^1)^n$ satisfying Eq.~\eqref{eq:closure_condition}.
We denote the Zariski closure of $K$ in $(\PP^1_\CC)^n$ by $K_\CC$.
\end{definition}

Throughout the paper, consecutive $R$-joints are assumed
to have distinct axes, and consecutive $P$-joints are
assumed to have nonparallel directions.

Following the terminology of \citeP{WP25}, we distinguish
between real mobility and complex mobility.

The \emph{real mobility} of $L$ is the real dimension
of the configuration set $K$. We call $L$ \emph{mobile} if $\dim_{\RR}K>0$.

A \emph{complex configuration} of $L$ is an $n$-tuple
$(t_1,\ldots,t_n)\in(\PP^1_\CC)^n$ satisfying
Eq.~\eqref{eq:closure_condition}, where $\equiv$
denotes equality up to multiplication by a nonzero
complex scalar.
The \emph{complex mobility} of $L$ is the complex
dimension of the Zariski closure of the set of all
complex configurations of $L$.


\begin{remark}
Since $K$ is semialgebraic, we have
$\dim_{\RR}K=\dim_{\CC}K_\CC$ \citeP[Chapter~2, Section~2.8]{BCR98}.
The Zariski closure of the set of all complex
configurations contains $K_\CC$.
Hence the complex mobility of $L$ $\ge$ the real mobility of $L$, see Example~\ref{ex:crrrr_planar_spherical_rigid}, and the inequality can be strict for some linkages \citeP[Remark~1]{ALS15}.
\end{remark}

\begin{figure}
    \centering
    \includegraphics[width=0.45\linewidth]{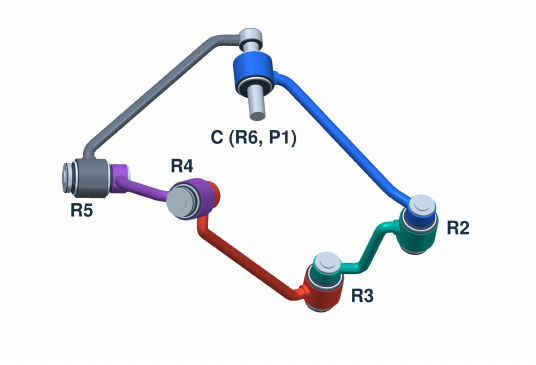}
    \includegraphics[width=0.45\linewidth]{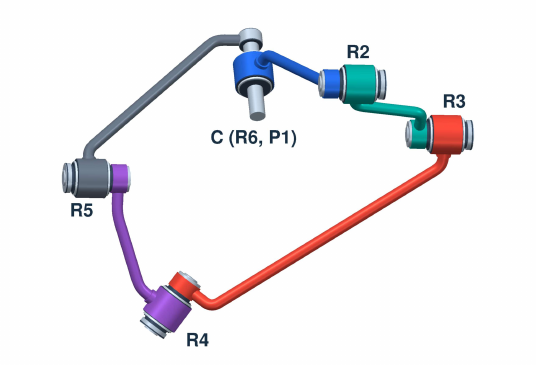}
    \caption{Two real configurations of a $P5R$ linkage}
    \label{fig:ex1}
\end{figure}

\begin{example}\label{ex:crrrr_planar_spherical_rigid}
Consider the $P5R$ linkage $L$ given by
\[
\begin{aligned}
h_1&=\eps\ii, & h_2&=\kk+2\eps\ii, & h_3&=\kk+\eps\ii,\\
h_4&=\frac{\ii+\jj+\kk}{\sqrt{3}}, & h_5&=\jj, & h_6&=\ii.
\end{aligned}
\]
The subchains $(h_1,h_2,h_3)$ and $(h_4,h_5,h_6)$ are planar
and spherical, respectively, and  $\dim_{\RR}\operatorname{span}_{\RR}
\{h_1,\ldots,h_6\}=\dim_\RR\operatorname{span}_{\RR}\{\ii,\jj,\kk,\eps\ii\}= 4. $ 

Since $m_4m_5m_6$ has zero dual part, so does $m_1m_2m_3$.
For finite $t_1,t_2,t_3$, the $\eps\jj$- and $\eps\ii$-coefficients
give successively
\[
t_1=-t_2-t_3,\qquad (t_2+t_3)^2+t_3^2+1=0.
\]
The two equations define a one-dimensional complex algebraic set but have no real solutions. 
With only one finite parameter
the dual part is nonzero, and with exactly two its $\eps\jj$-coefficient
is $-1$. Hence $t_1=t_2=t_3=\infty$.

Comparing coefficients in $m_4m_5\equiv\overline{m_6}$ gives
\[
(t_6,t_4,t_5)=(\infty,\infty,\infty)
\quad\text{or}\quad (1,-1/\sqrt{3},1).
\]
Thus $L$ has exactly two real configurations and mobility zero, see Figure~~\ref{fig:ex1}.
\end{example}

In \citeP{ALS15,GLS23}, the term \emph{mobility}
refers to complex mobility.
Following \citeP{HSS13Bonds,HegedusLiSchichoSchroecker2015BondsII},
we use the term \emph{mobility} to refer to real
mobility unless otherwise stated.

\subsection{Bond theory}

The theory of bonds was introduced in \citeP{HSS13Bonds} to study the
algebraic properties of the configuration set of linkages. We first recall some definitions and theorems from \citeP{HSS13Bonds}.

\begin{definition}[Bond]
A \emph{bond} is a point $\beta\in K_\CC$ satisfying
\[
    m_1(\beta)\cdots m_n(\beta)=0.
\]
The set of all bonds is denoted by $B$.
\end{definition}

\begin{definition}
A bond $\beta$ is \emph{attached} to $h_k$ if $N(m_k(\beta))=0$.
A bond $\beta$ \emph{connects} two distinct joints $h_i$ and $h_j$
if $\beta$ is attached to both joints and
\[
    m_i(\beta)m_{i+1}(\beta)\cdots m_j(\beta)=0,
    \qquad
    m_j(\beta)m_{j+1}(\beta)\cdots m_i(\beta)=0,
\]
where each product follows the cyclic order and includes both endpoints.
\end{definition}


The \emph{bond diagram} has the links as vertices and the joints as edges.
An additional line between two edges indicates that some bond connects
the corresponding joints.

%
%
\begin{definition}[Coupling space and dimension]
For a block $h_i,\ldots,h_j$ of consecutive joints, the \emph{coupling
space} $L_{i,\ldots,j}$ is the real linear span of all ordered products
\[
    h_{k_1}\cdots h_{k_s},
    \qquad i\le k_1<\cdots<k_s\le j,
\]
including the empty product $1$. The \emph{coupling dimension} is
$l_{i,\ldots,j}=\dim L_{i,\ldots,j}$.
\end{definition}


\begin{theorem}{\upshape (\citeP[Theorem~1]{HSS13Bonds})}
\label{thm:bond_theory}
If $h_1,h_2,\ldots,h_n$ are rotation quaternions such that $h_i$ and
$h_{i+1}$ have distinct axes 
for $i=1,\ldots,n-1$, the following hold:
\begin{enumerate}[label=\upshape(\alph*),ref=\alph*,nosep]
\item
The coupling dimensions $l_{1,\ldots,i}$ are even for all $1\le i\le
n$. 
\item\label{item:coupling_dimension}
The coupling dimension $l_{1,2}=4$. 
\item
If $\dim L_{1,2,3} = 4$, then the axes of $h_1$, $h_2$ and $h_3$ are either parallel or intersect at a common point. 
\item
If $\dim L_{1,2,3} = 6$, then the axes of $h_1$, $h_2$ and $h_3$
satisfy the Bennett conditions: the normal feet of $h_1$ and $h_3$ on
$h_2$ coincide and
$d_{12}/\sin\alpha_{12}=d_{23}/\sin\alpha_{23}$.
\end{enumerate}
\end{theorem}

\begin{definition}[Coupling variety]
For a sequence $h_i, h_{i+1}, \ldots, h_j$ of consecutive joints, 
the \emph{coupling variety} $X_{i,i+1,\ldots,j}$ is 
the set of all projective equivalence classes of the product
$(t_i-h_i)(t_{i+1}-h_{i+1})\cdots (t_j-h_j)$ with $t_k\in\PP^1$ if
$h_k$ is an $R$-joint and $t_k\in \PP^1\setminus \{[0:1]\}$ if $h_k$
is a $P$-joint. For a block listed in reverse cyclic order, the factors are
multiplied in the indicated order.
\end{definition}

Let $L=(h_1,\ldots,h_n)$ be a closed chain. We denote the links of $L$
by $o_1,\ldots,o_n$, with $h_i$ joining $o_{i-1}$ to $o_i$. 
For distinct links $o_i$ and $o_j$, the map
\[
f_{i,j}\colon K\longrightarrow \SE,
\qquad
(t_1,\ldots,t_n)\longmapsto m_{i+1}\cdots m_j,
\]
is called a \emph{coupling map}, which
gives the displacement of $o_j$ relative to $o_i$.
Write $C_{i,j}=f_{i,j}(K)$. When $C_{i,j}$ is one-dimensional,
$C_{i,j}$ is called the \emph{coupling curve}.
The coupling curve and the coupling variety are related by the
equality $ C_{i,j} = X_{i+1,\ldots,j}\cap X_{i,i-1,\ldots,j+1-n}$.  

Let $Q$ denote the primal part of the norm:
\[
Q(p+\eps q)=p\bar p,
\]
where quaternion conjugation is extended $\CC$-linearly.

\begin{definition}[Local distance and local joint length]
\label{def:local_distance}
For a bond $\beta\in K_\CC$ and a pair $(o_i, o_j)$ of links, the local
distance is
\[
d_\beta(i,j)
:=
\frac{1}{2}\operatorname{ord}_\beta Q(f_{i,j}),
\]
where $\operatorname{ord}_\beta Q(f_{i,j})$ is the
vanishing order of $Q(f_{i,j})$ at $\beta$.
The \emph{local joint length} of $h_i$ at $\beta$ is
\[
b_\beta(i):=d_\beta(i-1,i).
\]
\end{definition}

\begin{definition}[Distance and joint length]
The \emph{distance} $d(i,j)$ 
is defined by
\[
    d(i,j):=\deg(C_{i,j})\,\deg(f_{i,j}),
\]
where $\deg(C_{i,j})$ is the degree of the coupling curve as a
projective curve in $\PP^7$ and $\deg(f_{i,j})$ is the algebraic
degree of the coupling map $f_{i,j}:K\to C_{i,j}$.
The \emph{joint length} of $h_i$ is $b(i):=d(i-1,i)$ for
$i=1,\ldots,n$ with $d(0,1)=d(n,1)$.
\end{definition}

\begin{definition}[Connection number]
\label{def:connection_number}
For distinct joints $h_i$ and $h_j$, the
\emph{connection number} at a bond $\beta$ is
\[
k_\beta(i,j)
:=
d_\beta(i,j)+d_\beta(i-1,j-1)
-d_\beta(i,j-1)-d_\beta(i-1,j).
\]
\end{definition}

The proof of \citeP[Lemma~3]{HSS13Bonds} applies also to
prismatic joints and shows that every connection number
is an integer. Each conjugate pair $\{\beta,\bar{\beta}\}$ contributes
$|k_\beta(i,j)|$ lines between $h_i$ and $h_j$.
Positive values give solid lines and negative values give
dashed lines. No line is drawn when $k_\beta(i,j)=0$.

By \citeP[Theorem~4.4]{LiSchichoSchroecker2018Survey},
the distances and joint lengths satisfy
\[
d(i,j)=\sum_\beta d_\beta(i,j),
\qquad
b(i)=\sum_\beta b_\beta(i).
\]
The sums run over all bonds on $K_\CC$.

For ease of reference in our proofs, the following facts about
bond connections are recalled from \citeP{ALS15}.

\begin{enumerate}[label=\upshape(\roman*),ref=\roman*]
\item\label{item:bond-two-joints}
At least two joints are attached to every bond.

\item\label{item:bond-attached-connects}
If a bond $\beta$ is attached to $h_i$, then $\beta$ connects
$h_i$ to at least one other joint.

\item\label{item:moving-joint-bond}
If the parameter of $h_i$ varies along a motion, at least one
bond is attached to $h_i$.

\item\label{item:bond-consecutive-R}
A bond cannot connect two consecutive $R$-joints with distinct
axes.

\item\label{item:bond-parallel}
Let $h_i,h_{i+1},h_{i+2}$ be consecutive $R$-joints, with
distinct axes for each adjacent pair. If a bond connects $h_i$
and $h_{i+2}$ and either adjacent pair has parallel axes, then
all three axes are parallel.
%
\end{enumerate}


\section{Five-bar linkages with \texorpdfstring{$R$}{R} and
\texorpdfstring{$P$}{P} joints}

Fully active 
$5R$ linkages have been classified 
\citeP{HSS13Bonds,Karger1998ClassificationO5}.
In  fully active 
linkages of types $PPRRR$, $PRPRR$, $PPPRR$, and $PRPPR$,
all revolute axes are parallel to a common direction $u$.
For the two types with two prismatic joints, the mobility is two if
both prismatic directions are perpendicular to $u$. In the other
admissible case, prismatic direction is not perpendicular to $u$ \citeP{Pamidi1973NecessaryAS,Baker1989}.

\subsection{Necessary conditions}

The paper \citeP[Theorem 6]{ALS15} gives a necessary condition for a $P4R$ linkage:
\begin{theorem}
	\label{thm:PRclassification}
	Let $L=(h_1,\ldots,h_5)$ be a 5-linkage with at least one $P$-joint and all other joints of type
	$R$. 
    Assume that every joint moves.
    Then the following two cases are possible:
\begin{enumerate}[label=\upshape(\alph*),ref=\alph*,nosep]
		\item Up to cyclic shift, $h_1$ is the only $P$-joint, $h_2\parallel h_3$, and $h_4\parallel h_5$.
		$L$ has mobility $1$, and the relations $t_2=\pm t_3$ and $t_4=\pm t_5$
		hold on the configuration curve.
		\item All axes of $R$-joints are parallel.
	\end{enumerate}
\end{theorem}

For three consecutive joints of types $P$, $R$, and $R$, the following
lemma gives restrictions on bond connections from the prismatic joint.
In particular, a bond connecting the first and third joints forces the
two revolute axes to be parallel.

\begin{lemma}{\upshape (\citeP[Lemma 4]{ALS15})}
\label{lem:prr}
Assume that $h_i$ is a $P$-joint, and $h_{i+1}$ and $h_{i+2}$ are
$R$-joints.
\begin{enumerate}[label=\upshape(\alph*),ref=\alph*,nosep]
\item 
\label{item:prra}
The joints $h_i$ and $h_{i+1}$ cannot be connected by a bond.
\item
\label{item:prrb}
If the joints $h_i$ and $h_{i+2}$ are connected by a bond, then 
$h_{i+1} \parallel h_{i+2}$.
\end{enumerate}
\end{lemma}

In a $P4R$ linkage, when all revolute axes are parallel, the four
$R$-joints form a planar $4R$ linkage. With an active $P$-joint, the
generic mobility increases from one to two. The remaining case
satisfies $h_2\parallel h_3$ and $h_4\parallel h_5$. To determine the
direction of $h_1$ in this case, the next lemma considers a bond
connecting the two revolute joints in a consecutive $R$--$P$--$R$
sequence. For nonparallel revolute axes, the bond must also be
attached to the intervening $P$-joint, and the prismatic direction
lies along one of the two bisectors of the revolute axis directions.


\begin{lemma}
\label{lem:RPR}
Let $h_i,h_{i+1},h_{i+2}$ be three consecutive joints of types $R$, $P$,
and $R$, respectively, with unit directions $p_i,p_{i+1},p_{i+2}$.
Suppose that a bond $\beta$ connects $h_i$ and $h_{i+2}$.
\begin{enumerate}[label=\upshape(\alph*),ref=\alph*,nosep]
\item \label{item:rpr_para}
If $\beta$ is not attached to $h_{i+1}$, then the axes of
$h_i$ and $h_{i+2}$ are parallel.
\item \label{item:rpr_bisec}
If $\beta$ is attached to $h_{i+1}$, then
$p_i=\pm p_{i+1}p_{i+2}p_{i+1}^{-1}$. For nonparallel revolute axes, 
$p_{i+1}$ lies along one of the two angle bisectors of the
revolute axis directions $p_i$ and $p_{i+2}$.
\end{enumerate}
\end{lemma}

\begin{proof}
At the bond $\beta$, we have
\[
(t_i-h_i)(t_{i+1} - \eps p_{i+1})(t_{i+2}-h_{i+2})=0.
\]
Taking the primal part gives
\[
(t_i-p_i)t_{i+1}(t_{i+2}-p_{i+2})=0.
\]
	
If $\beta$ is not attached to $h_{i+1}$, then $t_{i+1} \neq 0$ and
$(t_i-p_i)(t_{i+2}-p_{i+2})=0.$ This is possible only when $p_{i}
\parallel p_{i+2}$, which gives Case~(\ref{item:rpr_para}). 

If $\beta$ is attached to $h_{i+1}$, then at $\beta$ we have 
$t_{i+1} = 0$ and
\[
(t_i-p_i-\eps q_i)\eps p_{i+1}(t_{i+2}-p_{i+2}-\eps q_{i+2})=0.
\]
Since $\eps^2 = 0$, the equation reduces to
\[
(t_i-p_i)p_{i+1}(t_{i+2}-p_{i+2})=0.
\]
After multiplying on the right by $p_{i+1}^{-1}$, we obtain 
\[
(t_i-p_i)(t_{i+2}-p_{i+1}p_{i+2}p_{i+1}^{-1})=0.
\]
This is possible only when $p_{i} = \pm p_{i+1}p_{i+2}p_{i+1}^{-1}$.
Since $S\setminus E \cong SE(3)$, the condition
$
p_{i} = \pm p_{i+1}p_{i+2}p_{i+1}^{-1}
$
means that the direction of $p_{i}$ is parallel
to the direction obtained by rotating $p_{i+2}$ about $p_{i+1}$ by
$180^\circ$. 
Hence, if $p_i\nparallel p_{i+2}$, then 
$p_{i+1}$ lies along one of the two angle bisectors of the
revolute axis directions $p_i$ and $p_{i+2}$, which is 
Case~(\ref{item:rpr_bisec}).
\end{proof}

\begin{remark}
In the second case of Lemma~\ref{lem:RPR}, 
assume that $p_i\nparallel p_{i+2}$.
Reversing the orientation of one axis interchanges the sum and
difference of the two unit directions, up to sign. The orientations
can therefore be chosen so that $p_{i+1}\parallel p_i+p_{i+2}$.
\end{remark}




In the nonparallel case of Theorem~\ref{thm:PRclassification},
the bond connections restrict the direction of the prismatic joint.

\begin{proposition}\label{prop:divide} 
Let $L=(h_1,\ldots,h_5)$ be a $P4R$ linkage with $P$-joint $h_1$ and
revolute joints satisfying $h_2\parallel h_3$, $h_4\parallel h_5$ and
$h_3\nparallel h_4$. Let
$p_i$ be the direction of $h_i$ for
$i=1,\ldots,5$. Assume that adjacent revolute joints have
distinct axes and that all joint parameters are nonconstant on the
configuration curve. Then $p_2=\pm p_1p_5p_1^{-1}$. Geometrically,
$p_1\parallel p_2\pm p_5$, namely, the prismatic direction $p_1$ lies
along one of the two angle bisectors of the revolute axis directions
$p_2$ and $p_5$.
\end{proposition}

\begin{proof}
Since $h_2$ moves, by Fact~(\ref{item:moving-joint-bond}), some bond
connects $h_2$ to another joint.  According to
Fact~(\ref{item:bond-consecutive-R}) and
Lemma~\ref{lem:prr}(\ref{item:prra}), Adjacent
$R$-joints or $P$-joint with distinct axes cannot be connected by a
bond. Thus the only candidates for a connection to $h_2$ are $h_4$ and
$h_5$.

Since $h_2\parallel h_3$, a bond connecting $h_2$ and $h_4$ would
imply $h_3\parallel h_4$ by Fact~(\ref{item:bond-parallel}),
contrary to the hypothesis $h_3\nparallel h_4$. Hence a bond $\beta$
connects $h_2$ and $h_5$.

Since $h_2\parallel h_3$ and $h_4\parallel h_5$, the hypothesis
$h_3\nparallel h_4$ also gives $h_2\nparallel h_5$.
For the cyclic triple $(h_5,h_1,h_2)$, the nonparallel axes of $h_5$
and $h_2$ exclude Case~(\ref{item:rpr_para}) of Lemma~\ref{lem:RPR}.
Thus $\beta$ is attached to $h_1$, and Case~(\ref{item:rpr_bisec}) of
Lemma~\ref{lem:RPR} gives $p_5=\pm p_1p_2p_1^{-1}$.
\end{proof}

\subsection{Bond diagram of \texorpdfstring{$P4R$}{P4R} linkages}
\label{sec:bond_diagram}

Throughout the subsection, let $L=(h_1,\ldots,h_5)$ be a closed $P4R$
linkage of mobility $1$ with $P$-joint $h_1$ and $R$-joints
$h_2,\ldots,h_5$. Let $K$ be the configuration curve of $L$. Assume
that $h_2\parallel h_3$, $h_4\parallel h_5$ and $h_3\nparallel h_4$.
Assume also that adjacent revolute joints have distinct axes and
that all joint parameters are nonconstant on the configuration curve
$K$.  For $i=1,\ldots,5$, let $p_i$ be the unit pure vectorial
quaternion representing the direction of $h_i$. We may choose
the signs of the joint quaternions so that $p_2=p_3$
and $p_4=p_5$.


%

Since $h_3$ and $h_4$ move, both joints must have a bond connection by
Facts~(\ref{item:moving-joint-bond})
and~(\ref{item:bond-attached-connects}).
The exclusion of adjacent pairs leaves $h_1$ and $h_5$ as candidates
for $h_3$, and $h_1$ and $h_2$ as candidates for $h_4$.

Since $h_4\parallel h_5$, by Fact~(\ref{item:bond-parallel}), a bond
connecting $h_3$ and $h_5$ would imply $h_3\parallel h_4$, which is
contrary to the hypothesis. Hence $h_3$ is connected to $h_1$ by a
bond.

The proof of Proposition~\ref{prop:divide} shows that a bond connects
$h_2$ and $h_5$ and that no bond connects $h_2$ and $h_4$. Since $h_1$
and $h_2$ are the only possible candidates for $h_4$, a bond connects
$h_4$ and $h_1$.

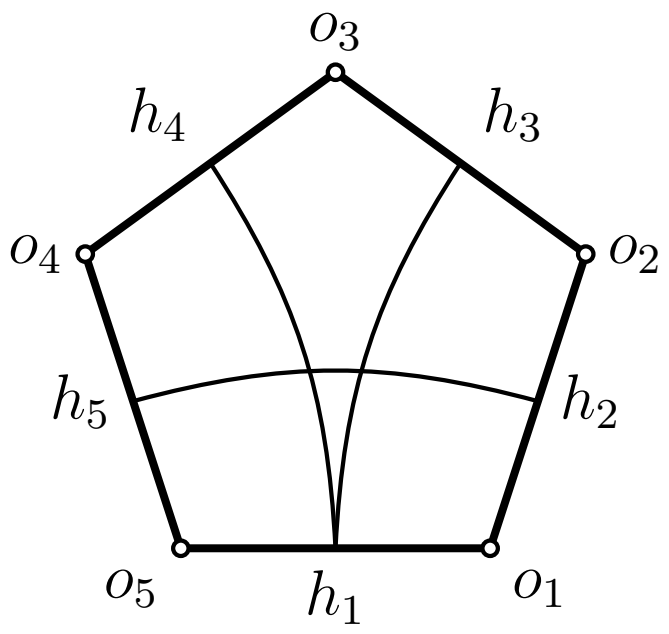
\begin{figure}[htbp]
	\centering
	\captionsetup{font=small}
	\begin{tikzpicture}[scale=1.45]
			\def\R{1.2}
			
			\foreach \i in {1,2,3,4,5} {
				\coordinate (O\i) at ({72*(\i-1)-54}:\R);
			}
			
			\draw[line width=1.5pt] (O1) -- (O2) -- (O3) -- (O4) -- (O5) -- cycle;
			
			\foreach \i in {1,2,3,4,5} {
				\draw[fill=white, thick] (O\i) circle (1pt);
			}
			
			\path (O5) -- (O1) node[midway] (H1) {};
			\path (O1) -- (O2) node[midway] (H2) {};
			\path (O2) -- (O3) node[midway] (H3) {};
			\path (O3) -- (O4) node[midway] (H4) {};
			\path (O4) -- (O5) node[midway] (H5) {};
			
			\draw[thick] (H1.center) to[bend left=15] (H3.center);
			\draw[thick] (H1.center) to[bend right=15] (H4.center);
			\draw[thick] (H2.center) to[bend right=15] (H5.center);
			
			\node[below right] at (O1) {$o_1$};
			\node[right]       at (O2) {$o_2$};
			\node[above]       at (O3) {$o_3$};
			\node[left]        at (O4) {$o_4$};
			\node[below left]  at (O5) {$o_5$};
			
			\node[below]       at (H1) {$h_1$};
			\node[right]       at (H2) {$h_2$};
			\node[above right] at (H3) {$h_3$};
			\node[above left]  at (H4) {$h_4$};
			\node[left]        at (H5) {$h_5$};
		\end{tikzpicture}
        \caption{Bond diagram of a $P4R$ linkage.}
\label{fig:bond_diagram_P4R}
\end{figure}

Therefore, all the connected pairs are $(h_1,h_3)$, $(h_1,h_4)$, and $(h_2,h_5)$.
Figure~\ref{fig:bond_diagram_P4R} shows the bond diagram of a
$P4R$ linkage.

To determine the multiplicities of the three bond connections in
Figure~\ref{fig:bond_diagram_P4R}, the proof of
Theorem~\ref{thm:diagram} uses the algebraic degrees $d(3,5)$ and
$d(3,1)$ of the coupling curves $C_{3,5}$ and $C_{3,1}$, respectively.
Theorem~\ref{thm:diagram} gives multiplicity one for each connection.


%
%


Lemma~\ref{lem:quadratic} describes the coupling variety of a chain
with one prismatic joint and two revolute joints, in analogy with
the three-revolute case in Theorem~3 of
\citeP{HegedusLiSchichoSchroecker2015BondsII}. 
The parametrizations obtained in the proof will be used
in Lemma~\ref{lem:injective_map} to show that the coupling
map $f_{3,5}$ has degree one.

By Proposition~\ref{prop:divide}, $p_1$ is parallel
to either $p_2+p_5$ or $p_2-p_5$. Since $p_2$ and $p_5$ are nonparallel
unit vectors, $(p_2\pm p_5)\cdot p_2=1\pm (p_2\cdot p_5) \ne 0$.
Hence $p_1\cdot p_2\ne0$.


\begin{lemma}\label{lem:quadratic}
The homogeneous ideals of $\overline{X_{3,2,1}}$ and
$\overline{X_{4,5}}$ are generated by linear and quadratic
polynomials, where the overline denotes the complex projective
Zariski closure.
\end{lemma}

\begin{proof}
Since $h_4$ and $h_5$ are revolute joints with distinct axes,
$l_{4,5}=4$ by
Theorem~\ref{thm:bond_theory}(\ref{item:coupling_dimension}).  
In the basis $1,-h_4,-h_5,h_4h_5$, the product
$(t_4-h_4)(t_5-h_5)$ has projective coordinates $(t_4t_5:t_5:t_4:1)$.
The complex projective closure of $X_{4,5}$ is therefore the Segre
quadric $x_0x_3-x_1x_2=0$ in the projective span. The ideal of
$\overline{X_{4,5}}$ is generated by the quadratic polynomial
$x_0x_3-x_1x_2$ and the linear equations defining the span.

For $X_{3,2,1}$, a common orientation of the parallel axes, a rigid
change of coordinates, and a rescaling of length give $h_2=\kk$ and
$h_3=\kk+\eps \ii$. The prismatic joint is represented by $h_1=\eps p_1$,
where $p_1=\alpha \ii+\beta \jj+\gamma \kk$ and $\gamma\ne0$.
All primal parts in $L_{3,2,1}$ lie in
$\operatorname{span}_{\RR}\{1,\kk\}$. The elements $h_2-h_3=-\eps \ii$
and $1+h_3h_2=-\eps \jj$ give two dual directions, and the condition
$\gamma\ne0$ gives two further independent dual directions from
$-h_1$ and $-h_2h_1$. Thus $-\eps \jj,-\eps \ii,1,\kk,-\eps p_1,-\eps \kk p_1$
form a basis of $L_{3,2,1}$.

The product $(t_3-h_3)(t_2-h_2)(t_1-h_1)$ defines a rational map
$\Phi$ from $(\PP^1_{\CC})^3$ to $\PP^5_{\CC}$.
The admissible real parameters are Zariski dense in the
domain of $\Phi$.
Since $\Phi$ is a continuous map in the Zariski topology, the inverse
image $\Phi^{-1}(\overline{X_{3,2,1}})$ is Zariski closed and contains
all admissible real parameters.  Thus
$\Phi^{-1}(\overline{X_{3,2,1}})$ is the entire domain, so
$\operatorname{im}\Phi\subseteq\overline{X_{3,2,1}}$.  Together with
$X_{3,2,1}\subseteq\operatorname{im}\Phi$, we obtain that
$ \overline{\operatorname{im}\Phi} = \overline{X_{3,2,1}}.$

The distinct axes of $h_2$ and $h_3$ give $l_{3,2}=4$, so the
two-joint product $(t_3-h_3)(t_2-h_2)$ is nonzero for all projective
parameters. Since the prismatic factor is invertible for $t_1\ne0$,
every base point has $t_1=0$. At $t_1=0$, the product vanishes
precisely when $(t_3-\kk)(t_2-\kk)=0$. A revolute parameter at infinity
contributes the identity factor, so $t_3$ and $t_2$ are finite at
a base point. The scalar and $k$ components give $t_3t_2=1$ and
$t_3+t_2=0$. Hence the two base points, in the order $(t_3,t_2,t_1)$,
are $(\mathrm{i},-\mathrm{i},0)$ and $(-\mathrm{i},\mathrm{i},0)$,
where $\mathrm{i}$ is the complex imaginary unit.

Projective changes of the parameters send the two base points
to $(\infty,\infty,\infty)$ and $(0,0,\infty)$. The six homogeneous
coordinate polynomials are trilinear and linearly independent
because the ordered subproducts span $L_{3,2,1}$. In the new
parameters, the vanishing conditions at the two base points
eliminate the monomials corresponding to $y_3y_2y_1$ and $y_1$.
A projective change of target coordinates therefore gives the
affine parametrization
\[
    (y_3,y_2,y_1)\longmapsto
    (1:y_3:y_2:y_3y_2:y_3y_1:y_2y_1).
\]

The image satisfies
\[
    x_0x_3-x_1x_2=0,\qquad x_1x_5-x_2x_4=0.
\]
On the chart $x_0=1$, the first equation determines $x_3$, and the
second defines an irreducible quadric. On the open set $x_1\ne0$,
the formulas $y_3=x_1$, $y_2=x_2$, and $y_1=x_4/x_1$ give the
inverse parametrization. The two quadrics form a complete
intersection of dimension three in $\PP^5_{\CC}$, and the section
$x_0=0$ is a union of planes. Every component therefore meets the
irreducible, reduced chart $x_0\ne0$. The complete-intersection
ideal is unmixed and hence prime. Thus the two quadratic
polynomials generate the ideal of $\overline{X_{3,2,1}}$ in the
projective span. The linear equations defining the span complete
the generators in $\PP^7_{\CC}$.

\end{proof}


\begin{lemma}\label{lem:injective_map}
The coupling map $f_{3,5}\colon K\to C_{3,5}$ has degree one.
\end{lemma}
\begin{proof}
The Segre parametrization of $X_{4,5}$ in the proof of
Lemma~\ref{lem:quadratic} determines $t_4$ and $t_5$ from the value
of $f_{3,5}$. The closure equation gives the projective equality
\[
    (t_4-h_4)(t_5-h_5)
    \equiv
    (-t_3-h_3)(-t_2-h_2)(-t_1-h_1),
\]
since inversion reverses the order of the complementary factors
and replaces each parameter by its negative.

In the coordinates of Lemma~\ref{lem:quadratic}, the parametrization
of $X_{3,2,1}$ has the inverse formulas
\[
    y_3=\frac{x_1}{x_0},\qquad
    y_2=\frac{x_2}{x_0},\qquad
    y_1=\frac{x_4}{x_1}
\]
on $x_0x_1\ne0$. The projective changes for the revolute parameters
send the nonreal values $\pm\mathrm{i}$ to $0$ and $\infty$.
The change for the prismatic parameter sends the excluded value
$0$ to $\infty$. Thus every admissible real triple gives finite
$y_1,y_2,y_3$ with $y_3\ne0$. The chart $x_0x_1\ne0$ therefore
contains $C_{3,5}$.

The inverse formulas and the inverse parameter changes determine
$(-t_3,-t_2,-t_1)$ from the complementary product. Together with
the Segre inverse, the formulas give a rational inverse to the
coupling map on a dense open subset of the complex projective
closure of $C_{3,5}$. Hence $\deg(f_{3,5})=1$.
%
%
\end{proof}

\begin{lemma}\label{lem:d35}
The algebraic degree of the coupling curve $C_{3,5}$ is $d(3,5)=2$.
\end{lemma}
\begin{proof}
The coupling equality gives $C_{3,5}=X_{4,5}\cap X_{3,2,1}$.
The primal parts of the products for $X_{4,5}$ lie in
$\operatorname{span}_{\RR}\{1,p_4\}$, and those for $X_{3,2,1}$
lie in $\operatorname{span}_{\RR}\{1,p_2\}$. Since
$h_2\parallel h_3$ and $h_3\nparallel h_4$, the directions $p_2$
and $p_4$ are nonparallel. The intersection of the two spans is
the scalar line, so every displacement in $C_{3,5}$ has a scalar
primal part.

In the basis $1,-h_4,-h_5,h_4h_5$, the primal
part is $(x_0-x_3)-(x_1+x_2)p_4$. Thus $C_{3,5}$ lies in the
plane $x_1+x_2=0$ in the projective span of $X_{4,5}$. The Segre
equation $x_0x_3-x_1x_2=0$ gives the smooth conic
$x_0x_3+x_1^2=0$ in that plane.

Since $t_4$ varies and the Segre parametrization is injective,
$C_{3,5}$ contains infinitely many points. The complex projective
Zariski closure of $C_{3,5}$ is therefore the conic and has
degree two. Lemma~\ref{lem:injective_map} gives
$\deg(f_{3,5})=1$, so $d(3,5)=2$.
	%
	%
	%
\end{proof}

\begin{lemma}\label{lem:nonnegative_connections}
Every connection number of the $P4R$ linkage $L$ is a non-negative
integer.
\end{lemma} 

\begin{proof}
Let $\beta\in K_\CC$ be a bond.
Since adjacent joints cannot be connected by a bond, we have
$k_\beta(i,i+1)=0$ for all $1\le i\le 5$.
Moreover, by \citeP[Lemma~4.3]{LiSchichoSchroecker2018Survey},
the local distances satisfy
\[
d_\beta(i-1,i+1)=b_\beta(i)+b_\beta(i+1).
\]
For joints $h_i$ and $h_{i+2}$, the definition of the connection
number and the above equality give
\[
\begin{aligned}
k_\beta(i,i+2)
&=d_\beta(i,i+2)+d_\beta(i-1,i+1)
  -d_\beta(i,i+1)-d_\beta(i-1,i+2)\\
&=b_\beta(i)+b_\beta(i+1)+b_\beta(i+2)
  -d_\beta(i-1,i+2) \ge 0.
\end{aligned}
\]
The last inequality follows from the triangle inequality
for local distances
\citeP[Lemma~4.2]{LiSchichoSchroecker2018Survey}.
Every pair of distinct joints in a five-joint cycle has the form
$(h_i,h_{i+1})$ or $(h_i,h_{i+2})$. Hence every local connection
number is a non-negative integer.
\end{proof}

\begin{theorem}\label{thm:diagram}
Excluding the case where all axes of the $R$-joints are parallel,
the bond diagram of a fully active $P4R$ linkage is shown in
Figure~\ref{fig:bond_diagram_P4R}.
\end{theorem}
\begin{proof}
%
Lemma~\ref{lem:d35} gives $b(4) + b(5) = d(3,5) = 2$.
Applying Lemma~\ref{lem:d35} to the reversed joint order
$(h_1,h_5,h_4,h_3,h_2)$ gives $b(3)+b(2)=d(3,1)=2$.  Since all four
revolute joints move, the joint lengths $b(j) > 0$ for all $2\le j\le
5$. Thus $b(2)=b(3)=b(4)=b(5)=1$.

By \citeP[Theorem~5]{HSS13Bonds}, with the extension to prismatic
joints in \citeP[Theorem~4.4]{LiSchichoSchroecker2018Survey},
each $b(i)$ equals the sum of the connection numbers involving the
joint $h_i$.
The only connected pairs are $(h_1,h_3)$, $(h_1,h_4)$, and
$(h_2,h_5)$, as we have shown at the beginning of this subsection.
Consequently, $b(3)=b(4)=b(2)=1$ implies that the sum of the
connection numbers for each pair is $1$.
By Lemma~\ref{lem:nonnegative_connections}, every connection number of
a $P4R$ linkage is a non-negative integer. Hence, for each of the
three connected joint pairs, the connection number equals $1$. The
bond diagram is therefore as shown in
Figure~\ref{fig:bond_diagram_P4R}.
\end{proof}

\subsection{Classification of \texorpdfstring{$P4R$}{P4R} linkages}

We first derive two necessary geometric conditions for full activity and mobility one. We then prove that the two conditions are also sufficient.

Let $L=(h_1,\ldots,h_5)$ and the configuration curve $K$ satisfy the assumptions at the beginning of Section~\ref{sec:bond_diagram}. Let $p=p_1$, $u=p_2=p_3$, and $v=p_4=p_5$.
For $j=2,\ldots,5$, let $q_j$ denote the dual part of $h_j$.
Thus
\[
h_2=u+\eps q_2,\qquad h_3=u+\eps q_3,
\]
\[
h_4=v+\eps q_4,\qquad h_5=v+\eps q_5,
\]
with $h_j^2=-1$ for $j=2,\ldots,5$. Let
\[
d_{23}:=u(q_3-q_2),
\qquad
d_{45}:=v(q_5-q_4).
\]
The vectors $d_{23}$ and $d_{45}$ are perpendicular to $u$ and
$v$, respectively.

\begin{corollary}{\upshape (\citeP[Corollary 4]{HSS13Bonds})}
\label{cor:param}
If a revolute joint $h_i$ is connected with multiplicity one to
exactly one other joint, then the configuration curve can be
parametrized by $t_i$, or equivalently, by the rotation angle at
$h_i$.
\end{corollary}

\begin{lemma}\label{lem:parameter}	
Let $h_i$ and $h_j$ be joints with $b(i)=b(j)=1$. Then each of $t_i$
and $t_j$ gives a birational parametrization of the configuration
curve $K$, namely,
$t_j=\frac{\lambda_1 t_i+\mu_1}{\lambda_2 t_i+\mu_2}$
for some $\lambda_1,\lambda_2,\mu_1,\mu_2\in\RR$ with
$\lambda_1\mu_2-\lambda_2\mu_1\ne0$.
\end{lemma}
\begin{proof}
For $k\in\{i,j\}$, the projective closure of the single-joint
coupling curve $C_{k-1,k}$ is a line with coordinate $t_k$.
Thus $b(k)$ equals the degree of the projection $K\to\PP^1$
given by $t_k$. Since $b(i)=b(j)=1$, both projections are
birational by Corollary~\ref{cor:param}.
The change of parameter from $t_i$ to $t_j$ is therefore a
birational map between projective lines over $\RR$, hence a
linear fractional transformation with real coefficients.
	
%
%
\end{proof}

Since $p_2=p_3$, $p_4=p_5$, and $u\nparallel v$, the primal
part of the closure equation gives $t_3=-t_2$ and $t_5=-t_4$,
as in the proof of Theorem~\ref{thm:PRclassification}
given in \citeP[Theorem 6]{ALS15}.

The bond diagram gives $b(2)=b(4)=1$.
By Lemma~\ref{lem:parameter}, the configuration curve can be
parametrized by $t_2$, and
$t_4=\frac{\lambda_1t_2+\mu_1}{\lambda_2t_2+\mu_2}$
with real coefficients. The reference configuration
$(t_1,\ldots,t_5)=(\infty,\ldots,\infty)$ belongs to $K$,
so $\lambda_2=0$. Hence $t_4=at_2+b$ for some
$a,b\in\RR$ with $a\ne0$.

A bond connecting $h_2$ and $h_5$ satisfies
$t_2=\pm\mathrm{i}$ and $t_5=\pm\mathrm{i}$.
Complex conjugation allows the choice $t_2=\mathrm{i}$.
Since $t_5=-t_4$, the value of $t_4$ at the bond is
$\pm\mathrm{i}$. Substitution into $t_4=at_2+b$ gives
$a\mathrm{i}+b=\pm\mathrm{i}$.
Since $a,b\in\RR$, we obtain $a=\pm1$ and $b=0$.
Thus $t_4=\pm t_2$.

Setting $t_2=t$ and $t_4=s$, the revolute joint parameters satisfy
\[
t_2=t,\quad t_3=-t,\quad t_4=s=\pm t,\quad t_5=-s.
\]

%
%
%

\begin{lemma}\label{lem:efficient}
If the coupling motion of the four $R$-joints
	\[
	(t-h_2)(-t-h_3)(s-h_4)(-s-h_5)
	\]
	 is a translation along the direction $p$ of the $P$-joint for all
$t$, then 
	\[
	d_{45}=p d_{23}p^{-1}.
	\]
\end{lemma}
\begin{proof}
Since $d_{23}=u(q_3-q_2)$ and $d_{23}\perp u$, we have
$ud_{23}=-d_{23}u$. Direct computation yields
	\[
	\begin{aligned}
		(t-h_2)(-t-h_3)
	&=(t-u-\eps q_2)(-t-u-\eps q_3)  \\ 
&=-(t^2+1)+\eps\bigl(-(t-u)q_3+q_2(t+u)\bigr)\\		
		&=-(t^2+1)+ \eps(t u d_{23}+d_{23})\\
		&
\equiv 1+ \eps\frac{t d_{23}u-d_{23}}{t^2+1},
	\end{aligned}
	\]
where $\equiv$ denotes equality up to a nonzero real scalar.
	
	Similarly, since $s = \pm t$, we have 
\[
 (s-h_4)(-s-h_5) \equiv 1+ \eps\frac{\pm t d_{45}v-d_{45}}{t^2+1}.
\]
Multiplying the normalized representatives of
$(t-h_2)(-t-h_3)$ and $(s-h_4)(-s-h_5)$ gives
	\[
	1 + \eps
	\frac{t (d_{23}u \pm d_{45}v) -d_{23} -d_{45}}{t^2+1}.
	\]
Since the coupling motion of the four $R$-joints is a translation
along $p$ for every real $t$, the dual part of the normalized product
is a scalar multiple of $p$. Thus, $t(d_{23}u\pm
d_{45}v)-d_{23}-d_{45}$ is also a scalar multiple of $p$.
Comparing the coefficient of $t$ and the constant term gives
\[
d_{23}u \pm d_{45}v \parallel p, \qquad d_{23} + d_{45} \parallel p.
\]

Conjugation by $p$ represents a half-turn about the direction $p$.
For every pure vectorial quaternion $x$, the vector
$x+pxp^{-1}$ is a scalar multiple of $p$.
In particular, $d_{23}+pd_{23}p^{-1}\parallel p$.
Subtracting $d_{23}+pd_{23}p^{-1}$ from $d_{23}+d_{45}$
shows that $d_{45}-pd_{23}p^{-1}\parallel p$.
	
Conjugation preserves perpendicularity, so $d_{23}\perp u$
implies $pd_{23}p^{-1}\perp pup^{-1}$.
By Proposition~\ref{prop:divide}, $v\parallel pup^{-1}$.
Therefore $pd_{23}p^{-1}$ and $d_{45}$ are both perpendicular
to $v$, and hence $d_{45}-pd_{23}p^{-1}\perp v$.

Finally, $p\perp v$ would imply $pvp^{-1}=-v$ and, by
Proposition~\ref{prop:divide}, $u=\pm pvp^{-1}=\mp v$,
contrary to $u\nparallel v$.
The only vector parallel to $p$ and perpendicular to $v$ is
therefore the zero vector. Hence $d_{45}=pd_{23}p^{-1}$.
%
%
%
\end{proof}


Proposition~\ref{prop:divide}, Theorem~\ref{thm:diagram}, and
Lemma~\ref{lem:efficient} establish the following necessary conditions
for the nonparallel case of Theorem~\ref{thm:PRclassification}.

\begin{enumerate}[label=\Roman*.,ref=\Roman*]
\item\label{item:P4R_bisector}
The prismatic direction $p$ lies along one of the two angle
bisectors of $u$ and $v$, namely $p\parallel u\pm v$,
by Proposition~\ref{prop:divide}.

\item
The bond diagram is shown in Figure~\ref{fig:bond_diagram_P4R},
by Theorem~\ref{thm:diagram}.

\item\label{item:P4R_displacement}
The identity $d_{45}=pd_{23}p^{-1}$ holds,
by Lemma~\ref{lem:efficient}.
\end{enumerate}

%
%

Conversely, the geometric conditions in
items~\ref{item:P4R_bisector} and~\ref{item:P4R_displacement}
are sufficient for full activity and mobility one.


\begin{theorem}\label{thm:P4R_sufficiency}
Let $h_1=\eps p$ represent a $P$-joint, and let
$h_2,h_3,h_4,h_5$ represent $R$-joints with primal parts
$u,u,v,v$, respectively. Assume that $u\nparallel v$ and
that consecutive revolute joints have distinct axes.
If $p\parallel u+v$ or $p\parallel u-v$, and
$d_{45}=pd_{23}p^{-1}$, then $L=(h_1,\ldots,h_5)$ is a
fully active closed $P4R$ linkage of mobility one.
\end{theorem}

\begin{proof}
Choose the same sign in $p\parallel u\pm v$ and $s=\pm t$,
and set $t_2=t$, $t_3=-t$, $t_4=s$, and $t_5=-s$.
Then $pup^{-1}=\pm v$, and
\[
\begin{aligned}
d_{23}+d_{45}
&=d_{23}+pd_{23}p^{-1},\\
d_{23}u\pm d_{45}v
&=d_{23}u+p(d_{23}u)p^{-1}.
\end{aligned}
\]
Both $d_{23}$ and $d_{23}u$ are pure vectorial quaternions,
because $d_{23}\perp u$. Conjugation by $p$ is a half-turn
about $p$, so both right-hand sides are scalar multiples of $p$.
The normalized product computed in the proof of
Lemma~\ref{lem:efficient} therefore represents a finite
translation along $p$ for every real $t$ and extends to the
identity at $t=\infty$. The $P$-joint can cancel each translation,
so the closure condition holds for every $t\in\PP^1_\RR$.

The axes of $h_2$ and $h_3$ are distinct, so $d_{23}\ne0$.
If the translation were constant, the normalized product
would be identically equal to $1$, because the value at
$t=\infty$ is $1$. Both numerator coefficients would then
vanish, implying
\[
d_{45}=-d_{23},
\qquad
d_{23}(u\mp v)=0.
\]
The second equality contradicts $d_{23}\ne0$ and
$u\nparallel v$, because every nonzero real quaternion is
invertible. Hence the prismatic parameter is nonconstant.
The four revolute parameters are also nonconstant.
Theorem~\ref{thm:PRclassification} therefore establishes
that $L$ has mobility one.
\end{proof}

The following algorithm constructs joint axes satisfying
the hypotheses of Theorem~\ref{thm:P4R_sufficiency}.

\begin{algorithm}[H]
	\caption{Constructing a $P4R$ linkage}
	\label{alg:P4R_construction}
	\begin{description}[
		style=multiline,
		leftmargin=5em,
		labelwidth=4.5em,
		labelsep=0.5em,
		itemsep=0pt,
		parsep=0pt,
		topsep=3pt
		]
		\item[Input] 
Two revolute axes $h_3=u+\eps q_3$ and
$h_4=v+\eps q_4$ with $u\nparallel v$.
		
		\item[Output] A fully active $P4R$ linkage $L=(h_1,h_2,h_3,h_4,h_5)$ of mobility one.
\end{description}

\begin{enumerate}[
    label=Step~\arabic*.,
    ref=\arabic*,
    leftmargin=*,
    itemsep=3pt,
    parsep=0pt
]
\item
Choose $p\parallel u+v$ or $p\parallel u-v$,
and set $h_1=\eps p$.

\item\label{step:P4R_translate}
Translate $h_3$ to a distinct parallel axis
$h_2=u+\eps q_2$.

\item
Compute $d_{23}=u(q_3-q_2)$ and
$d_{45}=pd_{23}p^{-1}$.

\item\label{step:P4R_last_axis}
Set $h_5=v+\eps(q_4+\bar v\,d_{45})$.
\end{enumerate}
		
%
%
%
\end{algorithm}

Step~\ref{step:P4R_translate} ensures $d_{23}\ne0$.
The vector $d_{45}=pd_{23}p^{-1}$ is nonzero and perpendicular
to $v$, so Step~\ref{step:P4R_last_axis} defines a revolute
axis $h_5$ distinct from $h_4$.
Theorem~\ref{thm:P4R_sufficiency} therefore applies to
the constructed joint axes.

\begin{remark}\label{rmk:another_construction}
The proof of Theorem~\ref{thm:P4R_sufficiency} provides a
motion for every $t\in\PP^1_\RR$, with $t_3=-t$.
Fix the link containing $h_3$ and $h_4$.
As $t$ ranges over $\PP^1_\RR$, the link containing $h_2$
and $h_3$ completes a full rotation about $h_3$.
The vector $d_{23}$ therefore traces a circle centered at
the origin in the plane perpendicular to $u$.
The circle intersects the plane perpendicular to $v$.
Choose a configuration with $d_{23}\perp v$ as the reference
configuration. The vector $d_{23}$ is perpendicular to both
$u$ and $v$, and hence to $p$, because $p\parallel u\pm v$.
Conjugation by $p$ is a half-turn about $p$, so
$pd_{23}p^{-1}=-d_{23}$.
Lemma~\ref{lem:efficient} therefore yields $d_{45}=-d_{23}$.

Up to a change of reference configuration,
Steps~\ref{step:P4R_translate}--\ref{step:P4R_last_axis}
of Algorithm~\ref{alg:P4R_construction} can therefore be replaced
by applying a common nonzero translation perpendicular to
$u$ and $v$ to $h_3$ and $h_4$, obtaining $h_2$ and $h_5$,
respectively. The translated axes satisfy
$d_{45}=-d_{23}=pd_{23}p^{-1}$, so
Theorem~\ref{thm:P4R_sufficiency} also applies to the
construction by a common translation.
A construction using a common translation also appears
in \citeP{Li2022P5R}.
\end{remark}


\section{Necessary conditions for \texorpdfstring{$P5R$}{P5R} linkages}

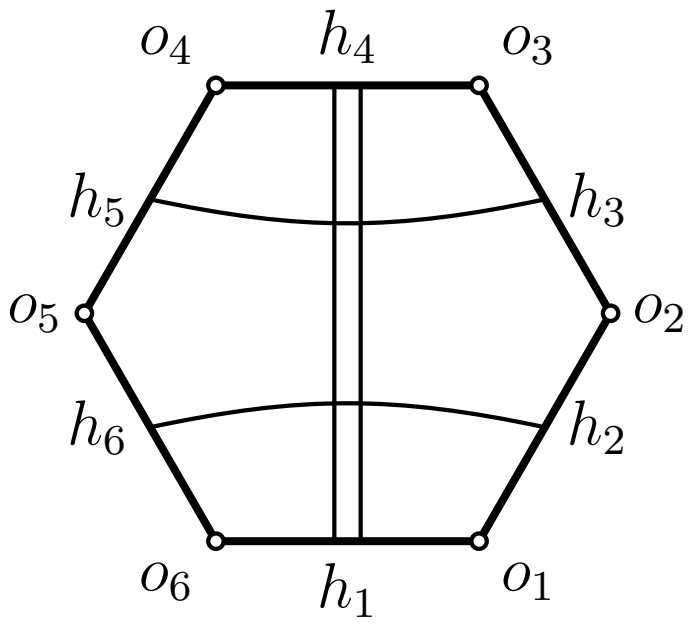
\begin{figure}[htbp]
\begin{center}
	\begin{tikzpicture}[scale=1.45]
		\def\R{1.2}
		\def\eps{0.06}
		
		\foreach \i/\ang in {
			1/-120,
			2/-60,
			3/0,
			4/60,
			5/120,
			6/180
		} {
			\coordinate (O\i) at (\ang:\R);
		}
		
		\draw[line width=1.5pt]
		(O1) -- (O2) -- (O3) -- (O4) -- (O5) -- (O6) -- cycle;
		
		\foreach \i in {1,2,3,4,5,6} {
			\draw[fill=white, thick] (O\i) circle (1pt);
		}
		
		\path (O1) -- (O2) node[midway] (H1) {};
		\path (O2) -- (O3) node[midway] (H2) {};
		\path (O3) -- (O4) node[midway] (H3) {};
		\path (O4) -- (O5) node[midway] (H4) {};
		\path (O5) -- (O6) node[midway] (H5) {};
		\path (O6) -- (O1) node[midway] (H6) {};
		
		\draw[thick] (-\eps,-1.0392) -- (-\eps,1.0392);
		\draw[thick] ( \eps,-1.0392) -- ( \eps,1.0392);
		
		\draw[thick] (H5.center) to[bend right=12] (H3.center);
		\draw[thick] (H6.center) to[bend left=12]  (H2.center);
		
		\node[below]       at (H1) {$h_1$};
		\node[right]       at (H2) {$h_2$};
		\node[right]       at (H3) {$h_3$};
		\node[above]       at (H4) {$h_4$};
		\node[left]        at (H5) {$h_5$};
		\node[left]        at (H6) {$h_6$};
		
		\node[below left]  at (O1) {$o_6$};
		\node[below right] at (O2) {$o_1$};
		\node[right]       at (O3) {$o_2$};
		\node[above right] at (O4) {$o_3$};
		\node[above left]  at (O5) {$o_4$};
		\node[left]        at (O6) {$o_5$};
		
	\end{tikzpicture}
\end{center}
  \caption{Bond diagram of the constructed $P5R$ linkages.}
  \label{fig:P5R-construction}
\end{figure}

In \citeP{Li2022P5R}, a Goldberg $5R$ linkage with
all offsets zero is merged with a $P4R$ linkage to
construct a family of $P5R$ linkages.
The bond diagram is shown in
Figure~\ref{fig:P5R-construction}.
The cut through $o_2$ and $o_5$ separates the subchains
$(h_3,h_4,h_5)$ and $(h_6,h_1,h_2)$.
Exactly two connecting lines cross the cut,
both joining $h_1$ and $h_4$.

The bond connection between $h_1$ and $h_4$ in
Figure~\ref{fig:P5R-construction} also occurs in every
$P5R$ linkage in which the $P$-joint $h_1$ moves and
no two consecutive $R$-joints have parallel axes.
The proof of Lemma~\ref{lem:necessaey_PRRRRR} uses
this connection to derive a necessary condition on
the direction of $h_1$.

We first recall the following ABC-lemma, which will
be used several times in the paper.

\begin{lemma}{\upshape (\citeP[Lemma 2.2]{GLS23}, ABC-lemma)}
\label{lem:abc}
Suppose that $A$, $B$ and $C$ are complex quaternions with zero norms.
Then
\[
ABC = 0 \implies AB = 0 \text{ or } BC = 0.
\]
\end{lemma}

\begin{lemma}\label{lem:necessaey_PRRRRR}
Let $L=(h_1,\ldots,h_6)$ be a $P5R$
linkage with $P$-joint $h_1$ and $R$-joints
$h_2,\ldots,h_6$.
Assume that no two consecutive $R$-joints have parallel
axes and that 
the $P$-joint $h_1$ moves.
For $i=1,2,6$, let $p_i$ be the unit pure vectorial
quaternion representing the direction of $h_i$.
Then $p_6=\pm p_1p_2p_1^{-1}$.
If $h_6\nparallel h_2$, the direction of $h_1$ lies
along one of the two angle bisectors of the directions
of $h_6$ and $h_2$.
\end{lemma}
\begin{proof}
Since the joint $h_1$ moves, there is a bond $\beta$ connecting $h_1$
to another joint.
The bond $\beta$ cannot connect $h_1$ to either adjacent
joint $h_2$ or $h_6$.
If $\beta$ connected $h_1$ to $h_3$, then
$h_2\parallel h_3$, whereas a connection between
$h_1$ and $h_5$ would imply $h_5\parallel h_6$.
Both conclusions contradict the hypothesis.
Hence $\beta$ connects $h_1$ and $h_4$.

At the bond $\beta$, we have 
$t_1=0$ and $t_4=\pm\mathrm{i}$, and 
\begin{equation*}
m_1m_2m_3m_4=0,
\qquad
m_4m_5m_6m_1=0.
\end{equation*}
For $i=2,\ldots,6$, let $A_i$ be the primal part of
$m_i(\beta)$.
Taking the dual parts of the two equations above and cancelling $p_1$, we
obtain
\[
A_2A_3A_4=0,
\qquad
A_4A_5A_6=0.
\]

If $A_2$ were invertible, then $A_3A_4=0$, implying
$h_3\parallel h_4$, a contradiction.
Thus $A_2$ has zero norm.
Suppose that $A_3$ also has zero norm.
Since $A_4$ has zero norm, Lemma~\ref{lem:abc} implies that
$A_2A_3=0$ or $A_3A_4=0$.
The first equality leads to $h_2\parallel h_3$,
and the second leads to $h_3\parallel h_4$.
Both conclusions contradict the hypothesis.
Therefore, $A_3$ is invertible.
The same argument applied to $A_4A_5A_6=0$ shows
that $A_5$ is invertible.

By the closure condition,
\[
\overline{m_5}\,\overline{m_4}\,\overline{m_3}
\equiv m_6m_1m_2.
\]
At $\beta$, the primal part of
$\overline{m_5}\,\overline{m_4}\,\overline{m_3}$
is $\overline{A_5}\,\overline{A_4}\,\overline{A_3}\ne0$,
because $A_3$ and $A_5$ are invertible and $A_4\ne0$.
In contrast, the primal part of $m_6m_1m_2$ vanishes
at $\beta$ because $t_1=0$.
If $m_6m_1m_2$ were nonzero at $\beta$, the two products
would remain proportional at $\beta$, 
contradicting the vanishing of only one primal part.
Therefore,
\[
m_6(\beta)m_1(\beta)m_2(\beta)=0.
\]

Taking the dual part of $m_6m_1m_2$ yields $A_6p_1A_2=0$.
The factors $A_2$ and $A_6$ are nonzero, and $p_1$ is
invertible, so neither $A_2$ nor $A_6$ is invertible.
Consequently, $t_2,t_6\in\{\pm\mathrm{i}\}$ at $\beta$.
Right multiplication by $p_1^{-1}$ now yields
\[
(t_6-p_6)(t_2-p_1p_2p_1^{-1})=0.
\]
Since $p_6$ and $p_1p_2p_1^{-1}$ are real unit pure
vectorial quaternions, the vanishing product implies
$p_6=\pm p_1p_2p_1^{-1}$.

When $h_6\nparallel h_2$, the identity
$p_6=\pm p_1p_2p_1^{-1}$ therefore means that $p_1$
lies along one of the two angle bisectors of the
directions $p_6$ and $p_2$.

%
\end{proof}

\begin{lemma}\label{lem:PRRRRR_parallel}
Let $L=(h_1,\ldots,h_6)$ be a $P5R$ linkage with
$P$-joint $h_1$ and $R$-joints $h_2,\ldots,h_6$.
Assume that $h_1$ moves and that
$h_6\parallel h_1\parallel h_2$.
Then at least one of the pairs
$(h_2,h_3)$, $(h_3,h_4)$, $(h_4,h_5)$ and $(h_5,h_6)$
has parallel axes.
\end{lemma}

\begin{proof}
Suppose, on the contrary, that no two consecutive
$R$-joints have parallel axes.
Let $p = p_6=p_1=p_2$.

The argument in the proof of
Lemma~\ref{lem:necessaey_PRRRRR} provides a bond $\beta$
connecting $h_1$ and $h_4$.
For $i=2,\ldots,6$, let $A_i$ be the primal part of
$m_i(\beta)$.
The same argument shows that
\[
A_2A_3A_4=0,
\qquad
A_4A_5A_6=0,
\qquad
m_6(\beta)m_1(\beta)m_2(\beta)=0,
\]
with $t_2(\beta),t_6(\beta)\in\{\pm\mathrm{i}\}$ and
$A_3,A_5$ invertible.
Since $A_4\ne0$, we have $A:=A_3A_4A_5\ne0$.

The closure equation
\[
m_3m_4m_5
\equiv
\overline{m_2}\,\overline{m_1}\,\overline{m_6}
\]
implies that the primal part of $m_3m_4m_5$ commutes
with $p$. 
The polynomial commutation identity also holds at
$\beta$, so $Ap=pA$.
The equations $A_2A_3A_4=0$ and $A_4A_5A_6=0$ imply
\[
pA=t_2(\beta)A,
\qquad
Ap=t_6(\beta)A.
\]
Therefore, $t_2(\beta)=t_6(\beta)$ because $A\ne0$.

On the other hand, taking the dual part of
$m_6(\beta)m_1(\beta)m_2(\beta)=0$ yields
$A_6\,p\,A_2=0$.
Then
\[
\begin{aligned}
0=A_6\,p\,A_2
&=(t_6(\beta)-p)\,p\,(t_2(\beta)-p)\\
&=t_6(\beta)+t_2(\beta)
+\bigl(t_6(\beta)t_2(\beta)-1\bigr)\,p.
\end{aligned}
\]
Thus, taking scalar parts of $A_6\,p\,A_2=0$ yields
$t_6(\beta)+t_2(\beta)=0$, contradicting
$t_2(\beta)=t_6(\beta)\ne0$.
\end{proof}

\begin{corollary}\label{cor:two_parallel}
Let $L$ be a $P5R$ linkage satisfying the hypotheses of
Lemma~\ref{lem:PRRRRR_parallel}.
Then at least two of the pairs
$(h_2,h_3)$, $(h_3,h_4)$, $(h_4,h_5)$ and $(h_5,h_6)$
have parallel axes.
\end{corollary}

\begin{proof}
Lemma~\ref{lem:PRRRRR_parallel} guarantees at least one
parallel pair.
Suppose, on the contrary, that exactly one of the four
pairs has parallel axes.
The spherical projection of $L$ reduces to a spherical $3R$
linkage after combining consecutive rotations about the
same axis. Since exactly one of the four pairs has parallel axes,
the three resulting axes are pairwise distinct.
Hence the spherical $3R$ linkage is rigid.

If $h_2\parallel h_3$, then $h_4$ and $h_5$ are fixed.
The remaining revolute joints $h_2,h_3,h_6$ have axes
parallel to the direction of $h_1$.
The product of the three revolute motions has no
translation component in that direction.
The closure equation therefore requires the displacement
of $h_1$ to remain constant, a contradiction.

If $h_3\parallel h_4$, then $h_5$ is fixed.
Removing $h_5$ leaves the $P4R$ linkage
$(h_1,h_2,h_3,h_4,h_6)$.
Since $h_1$ moves, a bond connects $h_1$ to another joint.
By Lemma~\ref{lem:prr}, the bond cannot connect $h_1$
to either adjacent joint $h_2$ or $h_6$.
A bond connecting $h_1$ to $h_3$ implies
$h_2\parallel h_3$.
A bond connecting $h_1$ to $h_4$ implies
$h_6\parallel h_4$, and hence $h_2\parallel h_3$
because $h_2\parallel h_6$ and $h_3\parallel h_4$.
Both possibilities contradict the assumption that
$(h_3,h_4)$ is the only additional parallel pair.

The cases $h_5\parallel h_6$ and $h_4\parallel h_5$
follow by reversing the cyclic order.
\end{proof}

	

A $6R$ linkage with a planar $RRR$ subchain and a spherical
$RRR$ subchain is known as Bennett's plano-spherical hybrid
\citeP{Baker2002DisplacementclosureEO,
HegedusLiSchichoSchroecker2015BondsII}.
Replacing the planar $RRR$ subchain with a planar $PRR$
subchain produces a $P5R$ linkage. 
The following lemma gives a sufficient condition for
mobility of the resulting linkage and will be applied
to $C4R$ linkages in
Theorem~\ref{thm:CRRRR_Case4_sufficent_spherical}. The dimension condition in Lemma~\ref{Lem:P5R_Planar_Spherical}
is sufficient but not necessary for mobility.
Nevertheless, the Example~\ref{ex:crrrr_planar_spherical_rigid} shows that the planar--spherical arrangement alone does not guarantee mobility.

\begin{lemma}\label{Lem:P5R_Planar_Spherical}
Let $L=(h_1,\ldots,h_6)$ be a closed $P5R$ linkage
such that $(h_1,h_2,h_3)$ is a planar $PRR$ subchain
and $(h_4,h_5,h_6)$ is a spherical $RRR$ subchain.
If
\[ 
\dim_{\RR}\operatorname{span}_{\RR}
\{h_1,\ldots,h_6\}=5, 
\]
then $L$ has mobility at least one.
\end{lemma}

\begin{proof}
We choose the common point of the axes $h_4,h_5,h_6$
as the origin $O$.
The dual parts of $h_4,h_5,h_6$ are therefore zero.
Let $u$ be a unit vector parallel to the axes of $h_2$
and $h_3$, and let $e_1,e_2$ be an orthonormal basis
of $u^\perp$. We identify $u,e_1,e_2$ with pure vectorial quaternions.

Let
\[
F=m_1m_2m_3,
\qquad
G=\overline{m_6}\,\overline{m_5}\,\overline{m_4}.
\]
The closure condition is $F\equiv G$.
At the initial configuration, $F\equiv G\equiv1$.
On a Zariski open neighborhood of the initial configuration,
we normalize $F$ and $G$ so that the scalar parts of both
primal parts are $1$.
The closure condition is then equivalent to $F=G$.

Since $F$ represents a planar displacement with normal $u$, its
primal part lies in $\operatorname{span}\{1,u\}$ and its dual part
lies in $\operatorname{span}\{e_1,e_2\}$. Therefore
\[
F=1+a u+\eps(b e_1+c e_2).
\]
The dual part of $G$ is zero, so
\[
G=1+g_1e_1+g_2e_2+g_3u.
\]
The coefficients $a,b,c,g_1,g_2,g_3$ are regular functions
of the joint parameters on the neighborhood used
for normalization.
The closure condition $F=G$ is therefore equivalent
to the five equations
\[
b=0,\qquad c=0,\qquad g_1=0,\qquad g_2=0,
\qquad a-g_3=0.
\]

In a sufficiently small neighborhood of the initial
configuration, we use local coordinates $x_i=1/t_i$
for $i=1,\ldots,6$ and represent each joint factor
by $1-x_i h_i$.
The primal scalar parts of both products have constant
term one and no linear terms. Hence normalization
preserves the linear terms of both products.
The linear part of $F-G$ is therefore
$
-\sum_{i=1}^6 x_i h_i.
$

Since
\[
F-G=b\eps e_1+c\eps e_2-g_1e_1-g_2e_2+(a-g_3)u
\]
and $\eps e_1,\eps e_2,-e_1,-e_2,u$ are linearly
independent, the rank of the Jacobian of
$b,c,g_1,g_2,a-g_3$ at the origin equals
\[
\dim_{\RR}\operatorname{span}_{\RR}
\{h_1,\ldots,h_6\}=5.
\]
By the real implicit function theorem, the configuration
set $K$ is locally a one-dimensional manifold.
Thus $L$ has mobility at least one.
	
	
	

\end{proof}

\section{Classification of \texorpdfstring{$C4R$}{C4R} linkages}
In \citeP{Pamidi1973NecessaryAS}, $35$ types of overconstrained
five-bar linkages with at least one $C$-joint or two $P$-joints
were considered. The corresponding existence criteria require
all axes of the $C$-, $R$-, and $H$-joints to be parallel.
The $C4R$ linkages considered here therefore belong to the
remaining cases. According to \citeP{Baker1978ParallelII},
the five-bar linkages remaining to be examined have no parallel
adjacent joint axes and contain at most one $P$-joint:
$C4R$, $CPRRR$, and $CRPRR$ linkages.
In this section, we derive necessary conditions for $C4R$
linkages and show that some of the conditions are also sufficient.

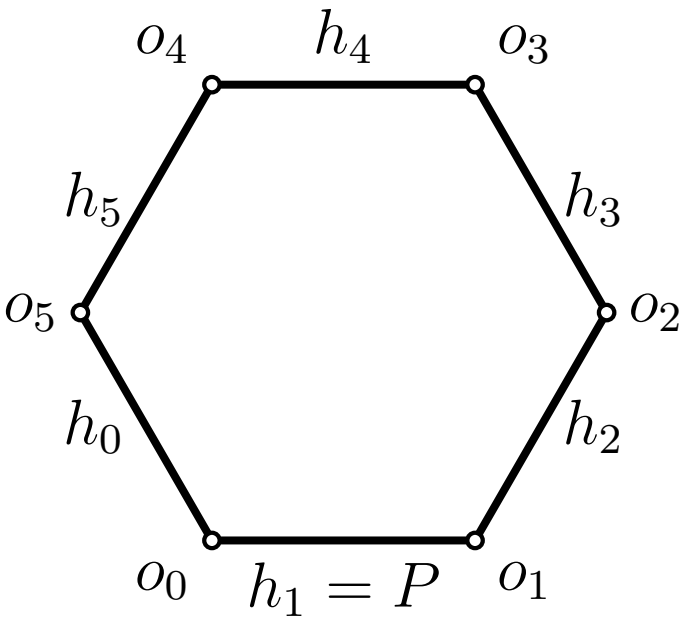
\begin{figure}[htbp]
	\centering
	\captionsetup{font=small}
	\begin{tikzpicture}[scale=1.45]
		\def\R{1.2}
		\def\eps{0.06}
		
		\foreach \i/\ang in {
			1/-120,
			2/-60,
			3/0,
			4/60,
			5/120,
			6/180
		} {
			\coordinate (O\i) at (\ang:\R);
		}
		
		\draw[line width=1.5pt]
		(O1) -- (O2) -- (O3) -- (O4) -- (O5) -- (O6) -- cycle;
		
		\foreach \i in {1,2,3,4,5,6} {
			\draw[fill=white, thick] (O\i) circle (1pt);
		}
		
		\path (O1) -- (O2) node[midway] (H1) {};
		\path (O2) -- (O3) node[midway] (H2) {};
		\path (O3) -- (O4) node[midway] (H3) {};
		\path (O4) -- (O5) node[midway] (H4) {};
		\path (O5) -- (O6) node[midway] (H5) {};
		\path (O6) -- (O1) node[midway] (H6) {};
		
		
		
		\node[below]       at (H1) {$h_1 = P$};
		\node[right]       at (H2) {$h_2$};
		\node[right]       at (H3) {$h_3$};
		\node[above]       at (H4) {$h_4$};
		\node[left]        at (H5) {$h_5$};
		\node[left]        at (H6) {$h_0$};
		
		\node[below left]  at (O1) {$o_0$};
		\node[below right] at (O2) {$o_1$};
		\node[right]       at (O3) {$o_2$};
		\node[above right] at (O4) {$o_3$};
		\node[above left]  at (O5) {$o_4$};
		\node[left]        at (O6) {$o_5$};
		
	\end{tikzpicture}
\caption{A $C4R$ linkage with the $C$-joint decomposed into
the $R$-joint $h_0$ and the $P$-joint $h_1$.}
\label{fig:crrrr-joint-order}
\end{figure}

Throughout this section, $L=(C,h_2,h_3,h_4,h_5)$ denotes a 
closed $C4R$ linkage. The cylindrical joint $C$ is
represented by two consecutive joints, a revolute joint $h_0$ about
the cylindrical axis and a prismatic joint $h_1$ with translation
direction parallel to the axis of $h_0$. The resulting $P5R$ chain is
written as $L = (h_0,h_1,h_2,h_3,h_4,h_5)$, as shown in
Figure~\ref{fig:crrrr-joint-order}.

\subsection{Necessary conditions for \texorpdfstring{$C4R$}{C4R} linkages}

In this subsection, we investigate the parallelism of
adjacent joint axes in $C4R$ linkages. The following
three lemmas provide the necessary conditions for the
classification in Theorem~\ref{thm:classification_of_CRRRR}.

\begin{lemma}\label{lem:CRRRR}
If the prismatic part $h_1$ of $C$ moves, then $L$ has
at least one pair of parallel adjacent joint axes.
\end{lemma}
\begin{proof}
Suppose, on the contrary, that the prismatic part $h_1$
of $C$ moves but no two adjacent joints of
$L=(C,h_2,h_3,h_4,h_5)$ have parallel axes.

By Lemma~\ref{lem:necessaey_PRRRRR}, the direction of the $P$-joint
$h_1$ lies along an angle bisector of the directions of $h_0$ and
$h_2$.  Then $h_0 \parallel h_1 \parallel h_2$ since $h_0 \parallel
h_1$. Thus the adjacent joints $C$ and $h_2$ have parallel axes,
contrary to the assumption. 
\end{proof}

\begin{lemma} \label{lem:C4R_two_parallel}
Assume that the prismatic part $h_1$ of $C$ moves.
If the $C$-joint is parallel to an adjacent $R$-joint,
then at least two additional pairs of adjacent joints
have parallel axes.
\end{lemma}
\begin{proof}
The conclusion follows directly from Corollary~\ref{cor:two_parallel}.
\end{proof}


\begin{lemma}
\label{lem:middle}
Let $L = (h_0,h_1,h_2,h_3,h_4,h_5)$ be a mobile $C4R$ linkage where
the $C$-joint is decomposed into a revolute joint $h_0$ and a prismatic
joint $h_1$.
Assume that the prismatic part $h_1$ of $C$ moves.
If $h_3\parallel h_4$, 
then at least one other pair of adjacent axes is parallel.
\end{lemma}

\begin{proof}
Suppose that $h_3,h_4$ are the only parallel neighbours. 
Let $h_1=\eps p_0$ and $h_j=p_j+\eps q_j$ for each revolute axis with
$p_3=p_4$.

We choose a bond $\beta$ attached to $h_1$, which exists since the
$P$-joint of $L$ moves.  At the bond $\beta$, the prismatic factor
$t_1-\eps p_0$ has $t_1=0$. 
Let $A_j=t_j-p_j$ for $j=0,2,3,4,5$. 
We use the following two claims.
\begin{claim}
\label{claim:bond_data}
At the bond $\beta$, the factors $A_2,\, A_5$ are invertible and
\[
t_0^2=-1,\quad t_1=0,\quad  t_3=-t_4=\pm\mathrm{i}.
\]
\end{claim}

\begin{claim}
\label{claim:primal_product}
Let $p=p_3=p_4$. The product
\[
D=(t_2+p_2)(t_0+p_0)(t_5+p_5)
\]
satisfies $D\in\operatorname{span}_{\CC}\{1,p\}\setminus\{0\} $
at the bond $\beta$.
\end{claim}

It follows from the closure equation that
\begin{equation}\label{eq:closure}
  (t_3-h_3)(t_4-h_4)
  \equiv (t_2+h_2)(t_1+h_1)(t_0+h_0)(t_5+h_5).
\end{equation}
Let
\begin{align*}
W_1&=(t_3-h_3)(t_4-h_4),\\
W_2&=(t_2+h_2)(t_1+h_1)(t_0+h_0)(t_5+h_5).
\end{align*}
Since $h_3$ and $h_4$ are distinct parallel axes, $q_3-q_4$ is a
nonzero real pure quaternion perpendicular to $p$. 
We compute $W_1$ and $W_2$ using
Claim~\ref{claim:bond_data} and obtain
\[
W_1=\eps\,(t_3-p)(q_3-q_4) \ \text{ and }\  
W_2=\eps\, t_0\, D
\quad \text{at } \beta.
\]
Since $q_3-q_4$ is invertible, $W_1$ is non-zero at $\beta$. By
Claim~\ref{claim:primal_product}, $W_2$ is also non-zero at $\beta$.
Therefore, the equation \eqref{eq:closure} extends
to $\beta$. 
Since $t_0\ne0$, the quaternion $D$ is proportional to
$(t_3-p)(q_3-q_4)$ at $\beta$.
Both $q_3-q_4$ and $p(q_3-q_4)$ are pure vectorial
quaternions perpendicular to $p$.
Hence $D$ is also pure vectorial and perpendicular to $p$,
contradicting Claim~\ref{claim:primal_product}.

In the following we prove the two claims.

{\itshape Proof of Claim~\ref{claim:bond_data}.} 
By Lemma~\ref{lem:prr}(\ref{item:prra}), 
$h_1$ cannot be
connected to either neighbour $h_0$ or $h_2$. 
If $h_1$ is connected to $h_3$ by a bond, then
Lemma~\ref{lem:prr}(\ref{item:prrb}) 
implies that
$h_2\parallel h_3$. 
If $h_1$ is connected to $h_5$, then
Lemma~\ref{lem:prr}(\ref{item:prrb}) 
implies that
$h_5\parallel h_0$. 
Thus $h_1$ is connected to $h_4$ by the bond $\beta$.
Thus at the bond $\beta$, we have
\[
(t_1-\eps p_0)(t_2-h_2)(t_3-h_3)(t_4-h_4)=0,
\quad
(t_4-h_4)(t_5-h_5)(t_0-h_0)(t_1-\eps p_0)=0.
\]
Taking coefficients of $\eps$ and multiplying them by $p_0^{-1}$, we
obtain
\begin{equation}
\label{eq:A5_invertible}
A_2 A_3 A_4=0,\quad A_4 A_5 A_0=0 
\quad \text{at }\beta.
\end{equation}
By commuting $h_0$ and $h_1$, the same arguments show that
\begin{equation}
\label{eq:A2_invertible}
A_0 A_2 A_3=0 
\quad \text{at }\beta.
\end{equation}

We first prove that $A_0$ is not invertible. Suppose that $A_0$ is
invertible, then it follows from the second identity in
\eqref{eq:A5_invertible} that $A_4 A_5=0$, which leads to
$h_4\parallel h_5$, a contradiction. Therefore
$A_0$ has zero norm and $t_0^2+1=0$.

Suppose next that $A_5$ is not invertible. Then $A_4,\ A_5$ and $A_0$
all have zero norm. Applying 
Lemma~\ref{lem:abc} 
to the second identity in
\eqref{eq:A5_invertible} gives
\[
A_4 A_5=0\quad\text{or}\quad A_5 A_0=0,
\]
which implies that $h_4\parallel h_5$ or $h_5\parallel h_0$. Both are
excluded. Hence $A_5$ is invertible.

Similarly, $A_2$ is invertible by applying 
Lemma~\ref{lem:abc} 
to the identity in
\eqref{eq:A2_invertible}.

Finally, cancelling $A_2$ in the first identity in
\eqref{eq:A5_invertible} yields $A_3A_4=0$. 
With $p=p_3=p_4$ and $t_4^2=-1$, the equation $A_3A_4=0$ becomes
\[
0=(t_3-p)(t_4-p)=(t_3+t_4)(t_4-p).
\] 
Since $t_4-p\ne0$, we obtain that $t_3=-t_4=\pm\mathrm{i}$. This proves
Claim~\ref{claim:bond_data}.

{\itshape Proof of Claim~\ref{claim:primal_product}.}
Recall that
$ W_1 \equiv W_2 $ where
\begin{align*}
&W_1=(t_3-h_3)(t_4-h_4),\\
&W_2=(t_2+h_2)(t_1+h_1)(t_0+h_0)(t_5+h_5).
\end{align*}
Taking the primal parts of $W_2$ and $W_1$, we obtain that
\[
t_1 D = t_1 (t_2+p_2)(t_0+p_0)(t_5+p_5)
\equiv (t_3-p)(t_4-p)\in \operatorname{span}_{\CC}\{1,p\}.
\]
Thus $D\in\operatorname{span}_\CC\{1,p\}$ on a Zariski dense 
open subset of the configuration set 
where $t_1\ne 0.$ 
Since this inclusion 
$D\in\operatorname{span}_\CC\{1,p\}$ is given by polynomial 
equations in homogeneous joint coordinates
and $\beta$ is contained in the projective closure of the configuration set, 
we have $D\in\operatorname{span}_\CC\{1,p\}$ at $\beta$.
Moreover, by Claim~\ref{claim:bond_data}, $t_2+p_2$ and $t_5+p_5$ 
are invertible at $\beta$, so $D\ne 0$ since
$t_0+p_0\ne 0$ at $\beta$. Therefore, $D\in
\operatorname{span}_{\CC}\{1,p\}\setminus\{0\} $ at the bond
$\beta$.
\end{proof}

We regard $C4R$ linkages as $P5R$ linkages in which the $P$-joint is
combined with an adjacent parallel $R$-joint.  If the $P$-joint is
parallel to both adjacent $R$-joints, combining the $P$-joint with
either adjacent $R$-joint gives equivalent $C4R$ linkages.  Cyclic
shifts and reversals of the joint order also give equivalent linkages.

\begin{theorem}
\label{thm:classification_of_CRRRR}
Let $L$ be a mobile $C4R$ linkage. 
Unless all five joint axes are parallel, assume that
$L$ admits a fully active motion.
Up to equivalence, 
the axes of $L$ satisfy one of the following conditions.
\begin{enumerate}[label=\upshape(\roman*),ref=\roman*,nosep]
\item\label{item:all_parallel} All five axes are parallel.
\item\label{item:3+2} $C\parallel h_2\parallel h_3$ and
      $h_4\parallel h_5$, with $h_3\nparallel h_4$. 
\item\label{item:2+3} $C\parallel h_2$ and
      $h_3\parallel h_4\parallel h_5$, with $h_2\nparallel h_3$. 
\item\label{item:only_one_parallel} $h_4\parallel h_5$ is the only
      parallel pair of adjacent axes.
\end{enumerate}
\end{theorem}

\begin{proof}
We represent the $C$-joint by two consecutive joints, a
revolute joint $h_0$ and a prismatic joint $h_1$. The translation
direction of $h_1$ is parallel to the axis of $h_0$, and
$L=(h_0,h_1,h_2,h_3,h_4,h_5)$ where $h_2,h_3,h_4,h_5$ are all $R$-joints.
If all five joint axes are parallel, we have 
Case~(\ref{item:all_parallel}).
For the remainder of the proof, we fix a fully active
motion of $L$ and form maximal parallel blocks in the
cyclic order $h_0,h_2,h_3,h_4,h_5$.

\smallskip\noindent
\textit{Case 1. The cylindrical axis is parallel to an adjacent axis.}
After reversing the cyclic order if necessary, we may assume that $C\parallel h_2$. 
By Lemma~\ref{lem:C4R_two_parallel}, at least three pairs
of adjacent axes are parallel.
If four adjacent pairs are parallel, then all five axes
are parallel, contrary to the assumption.

It remains to consider the situation where exactly three adjacent
pairs are parallel. Then the two remaining pairs separate the cyclic
chain into two maximal blocks. 
A block of size one would have a constant rotation angle, contrary to full activity. The two blocks therefore have sizes two and three, and we denote them by $S_1$ and $S_2$, respectively.
If $h_0\in S_1$, then by the assumption that $h_0\parallel h_2$, we
have $S_1=\{h_0,h_2\}$ and $S_2=\{h_3,h_4,h_5\}$,
which gives Case~(\ref{item:2+3}).
If $h_0\in S_2$, then again by the assumption that $h_0\parallel h_2$
there are two possibilities: 
\begin{itemize}
\item 
$S_2 = \{h_0,h_2,h_3\}$ and $S_1=\{h_4,h_5\}$. This gives
Case~(\ref{item:3+2}) directly;
\item
$S_2 = \{h_5,h_0,h_2\}$ and $S_1=\{h_3,h_4\}$. Note that
\[
L = (h_0, h_1, h_2, h_3, h_4, h_5) = (h_5, h_0, h_1, h_2, h_3, h_4)
= (h_5, h_1, h_0, h_2, h_3, h_4 ).
\]
Combining $h_5$ and $h_1$ into a new $C$-joint $C^\prime$, we get
$C^\prime \parallel h_0 \parallel h_2$ and $h_3\parallel h_4$, and
relabeling indices gives Case~(\ref{item:3+2}).
\end{itemize}

\smallskip\noindent
\textit{Case 2. The cylindrical axis is parallel to neither adjacent
axis.}
By Lemma~\ref{lem:CRRRR}, at least one of the pairs $(h_2,h_3)$,
$(h_3,h_4)$, $(h_4,h_5)$ is parallel. If two or three of the pairs are
parallel, the blocks form a spherical $3R$- or $2R$-linkage,
respectively, with distinct axes. In either case the spherical
projected linkage is rigid. Since the $C$-joint forms a block by itself,
the rotation angle of $h_0$ 
is then constant, contradicting full activity. 
Lemma~\ref{lem:middle} shows that the parallel pair cannot be
$(h_3,h_4)$.
If $h_4\parallel h_5$, then we have Case~(\ref{item:only_one_parallel}). If
$h_2\parallel h_3$, then 
\[
L=(h_5,h_4,h_3,h_2,h_1,h_0)
=(h_1,h_0,h_5,h_4,h_3,h_2)
=(h_0,h_1,h_5,h_4,h_3,h_2),
\]
which also gives Case~(\ref{item:only_one_parallel}).
\end{proof}

\begin{figure}
    \centering
    \includegraphics[width=0.3\linewidth]{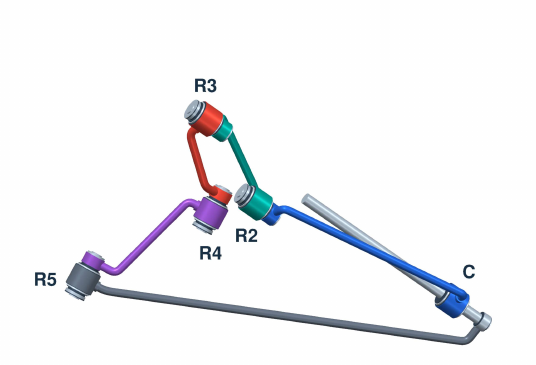}
    \includegraphics[width=0.3\linewidth]{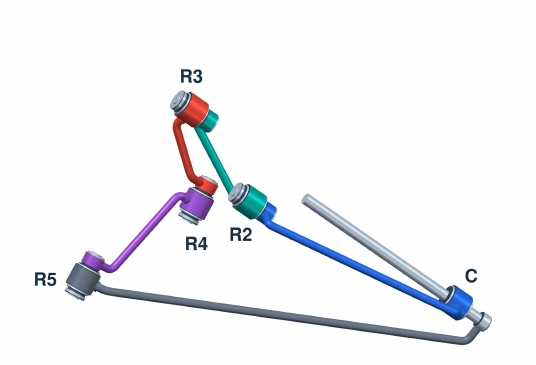}
    \includegraphics[width=0.3\linewidth]{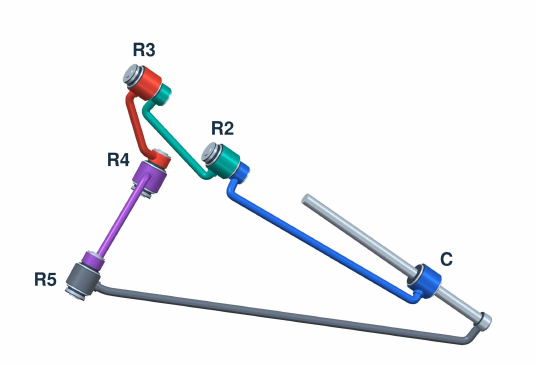}
    \includegraphics[width=0.3\linewidth]{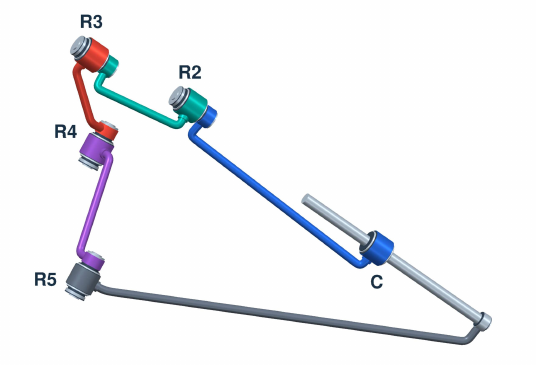}
    \includegraphics[width=0.3\linewidth]{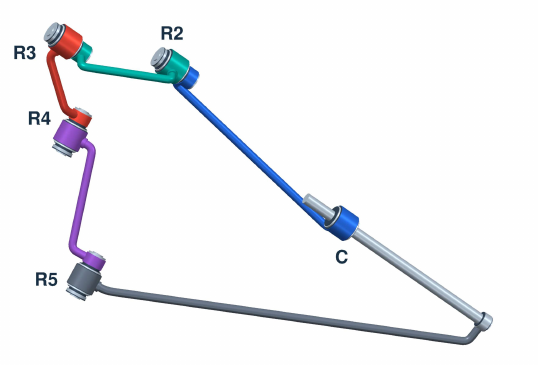}
    \includegraphics[width=0.3\linewidth]{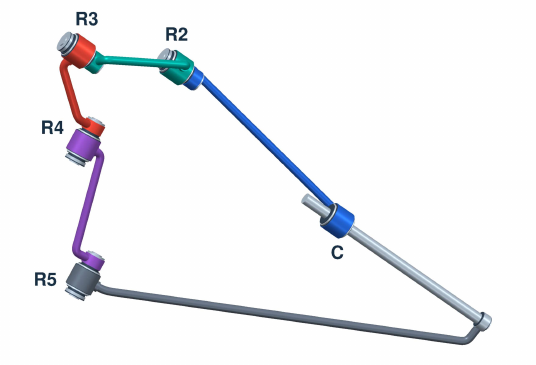}
    \includegraphics[width=0.3\linewidth]{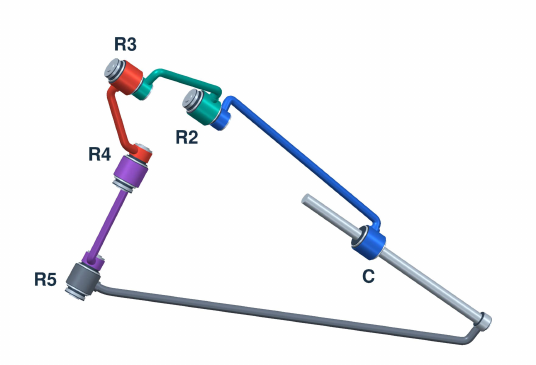}
    \includegraphics[width=0.3\linewidth]{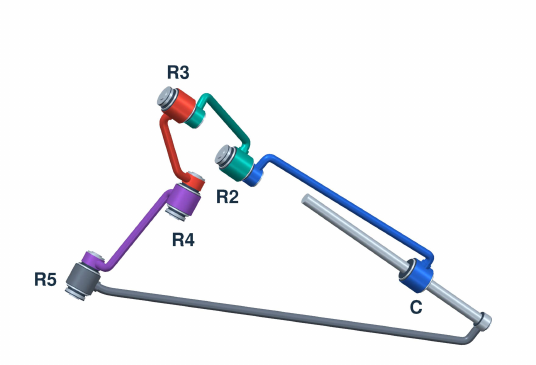}
    \includegraphics[width=0.3\linewidth]{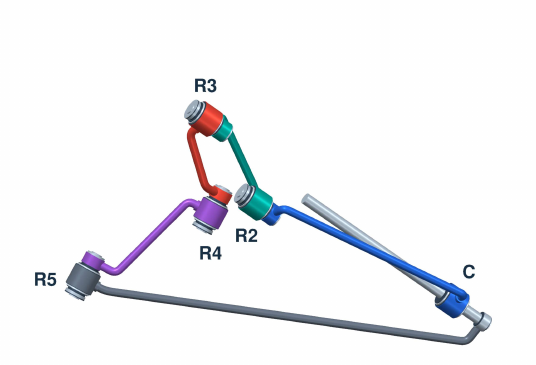}
    \caption{Nine real configurations of a $C4R$ linkage prescribed the vertical Darboux motion}
    \label{fig:ex2}
\end{figure}

Theorem~\ref{thm:classification_of_CRRRR} classifies
$C4R$ linkages admitting a fully active motion into
three cases according to the parallelism of
adjacent joint axes.
In Case~(\ref{item:all_parallel}), the prismatic joint
is fixed, and the linkage reduces to a planar $5R$
linkage, which generically has mobility two.
We now present examples of Cases~(\ref{item:3+2}),
(\ref{item:2+3}), and (\ref{item:only_one_parallel}),
together with the corresponding bond diagrams.
\begin{example}\label{ex:C4R_case_ii} 
The following $C4R$ linkage is obtained by factoring
a motion polynomial representing a vertical Darboux
motion \citeP{SiegelePfurner2023Darboux}.
	\begin{align*}
		h_0 &=\kk,\\
		h_1 &=\eps\kk,\\
		h_2 &=\kk+\eps\ii,\\
		h_3 &=-\kk-\frac{1}{4}\eps\ii- \eps\jj ,\\
		h_4 &=-\frac{4}{9}\ii-\frac{8}{9}\jj +\frac{1}{9}\kk,\\
		h_5 &=\ii\left(\frac{4}{9}-\frac{7}{4}\eps\right)+\jj\left(\frac{8}{9}+\eps\right)-\kk\left(\frac{1}{9}-\eps\right).
	\end{align*}
Since $C\parallel h_2\parallel h_3$, $h_4\parallel h_5$
and $h_3\nparallel h_4$, the linkage belongs to
Case~(\ref{item:3+2}), see nine configurations in Figure~\ref{fig:ex2} and bond diagram in Figure~\ref{fig:crrrr-vertical-darboux}.
\end{example}

\begin{figure}
    \centering
    \includegraphics[width=0.3\linewidth]{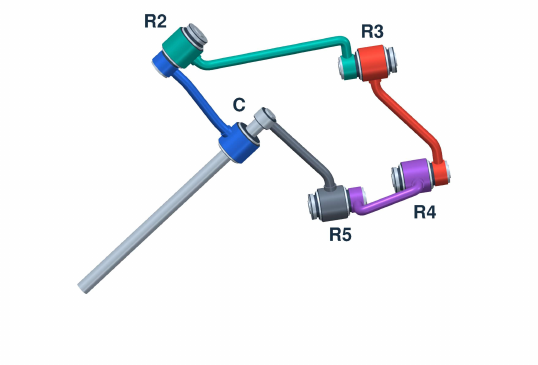}
    \includegraphics[width=0.3\linewidth]{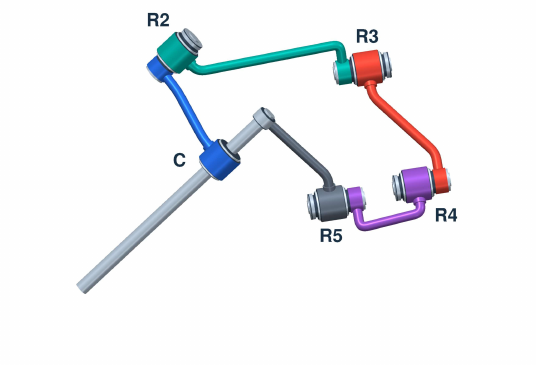}
    \includegraphics[width=0.3\linewidth]{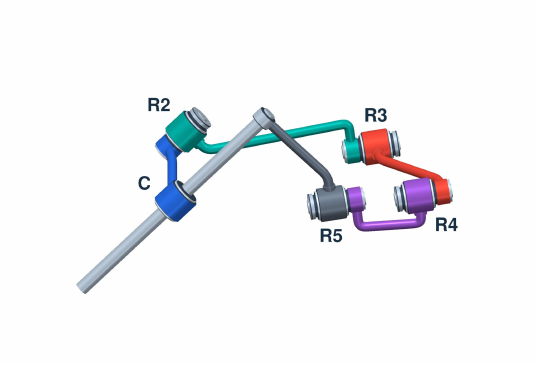}
    \includegraphics[width=0.3\linewidth]{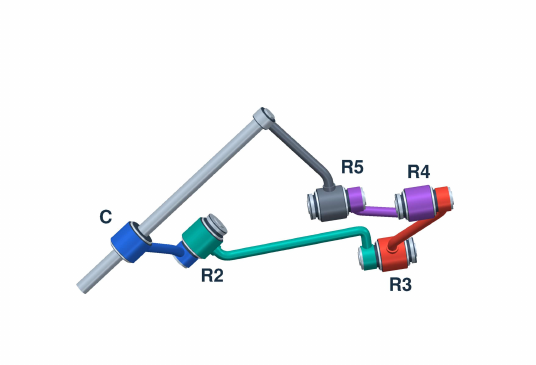}
    \includegraphics[width=0.3\linewidth]{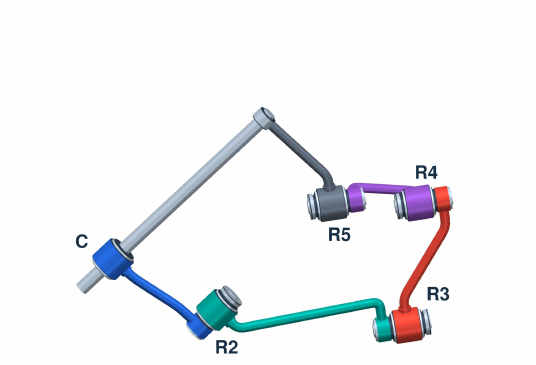}
    \includegraphics[width=0.3\linewidth]{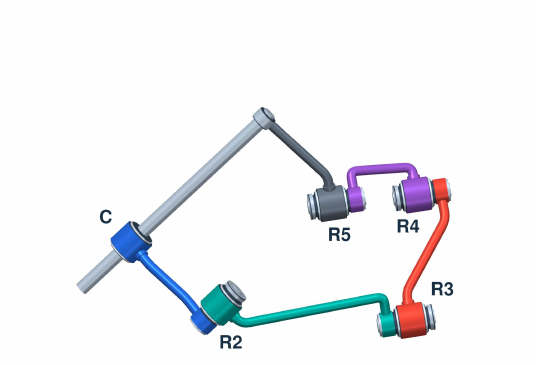}
    \includegraphics[width=0.3\linewidth]{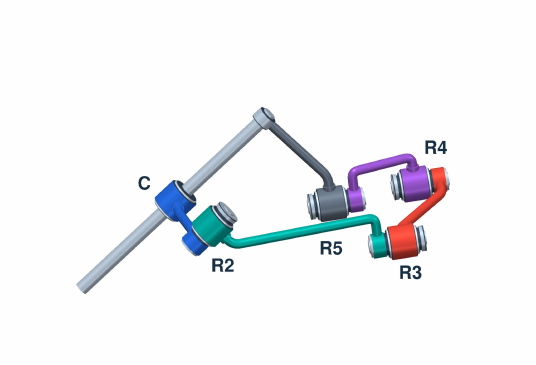}
    \includegraphics[width=0.3\linewidth]{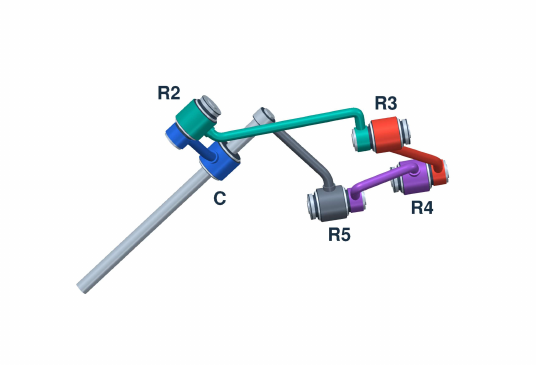}
    \includegraphics[width=0.3\linewidth]{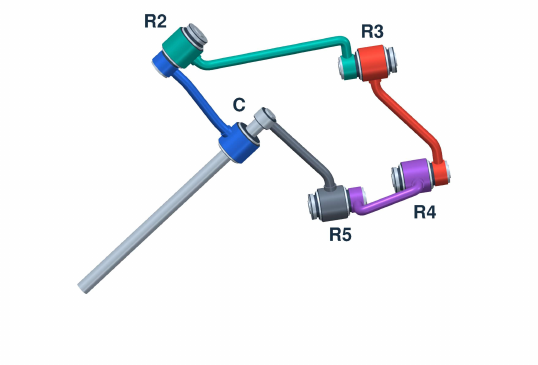}
    \caption{Nine real configurations of a $C4R$ linkage construction in
	\cite[Section~3.2]{LeeHerve2015VDM}}
    \label{fig:ex3}
\end{figure}

\begin{example}\label{ex:C4R_case_iii}
	
	Following the $C_{\parallel}R_{\parallel}$--$HHH$ construction in
	\citeP[Section~3.2]{LeeHerve2015VDM}, set the common pitch of the
	three parallel helical joints to zero. 
The cylindrical joint $C$ is represented by the revolute
joint $h_0$ and the prismatic joint $h_1$.
Let $u=(3\ii+4\kk)/5$. We obtain the following example.
	\begin{align*}
		h_0 &=\kk,\\
		h_1 &=\eps\kk,\\
		h_2 &=\kk-8\eps\jj,\\
		h_3 &=u,\\
		h_4 &=u+9\eps\jj,\\
		h_5 &=u+10\eps\jj.
	\end{align*}
Since $C\parallel h_2$, $h_3\parallel h_4\parallel h_5$
and $h_2\nparallel h_3$, the linkage belongs to
Case~(\ref{item:2+3}), see nine configurations in Figure~\ref{fig:ex3} and bond diagram in Figure~\ref{fig:crrrr-cr-rrr}.
\end{example}

\begin{figure}
    \centering
    \includegraphics[width=0.3\linewidth]{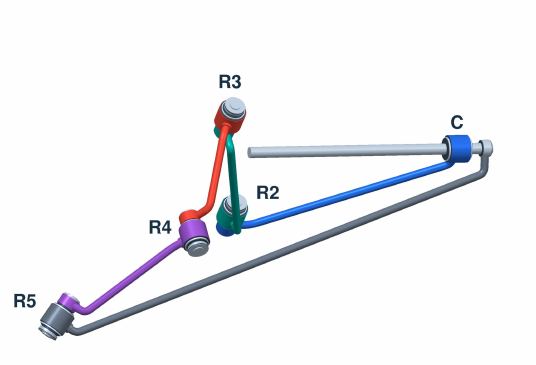}
    \includegraphics[width=0.3\linewidth]{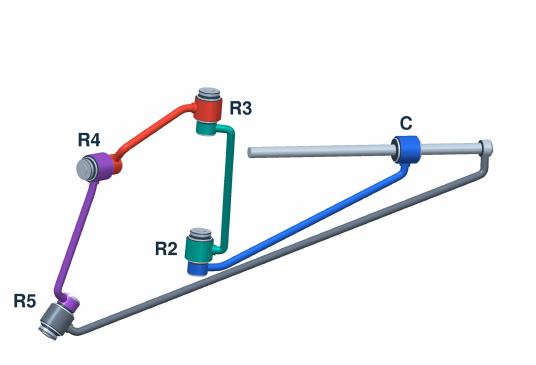}
    \includegraphics[width=0.3\linewidth]{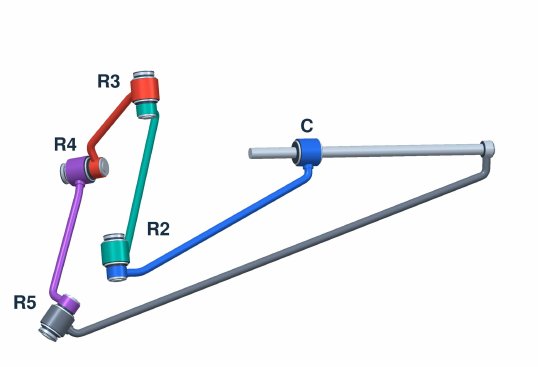}
    \includegraphics[width=0.3\linewidth]{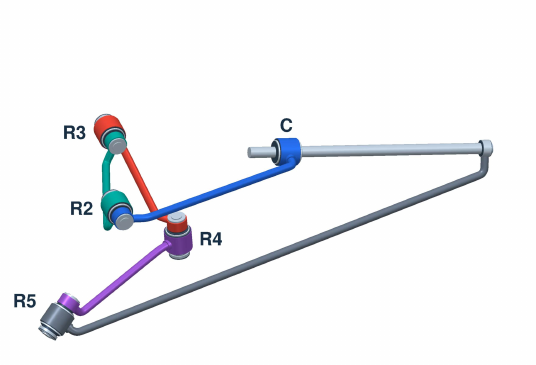}
    \includegraphics[width=0.3\linewidth]{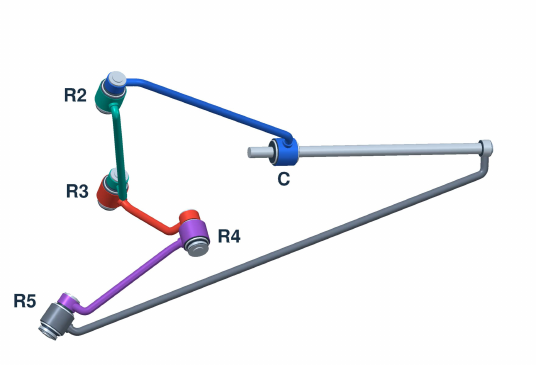}
    \includegraphics[width=0.3\linewidth]{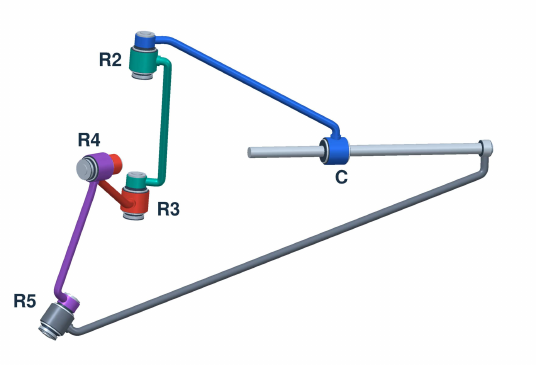}
    \includegraphics[width=0.3\linewidth]{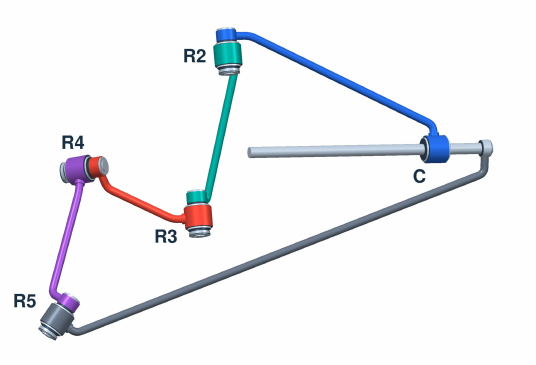}
    \includegraphics[width=0.3\linewidth]{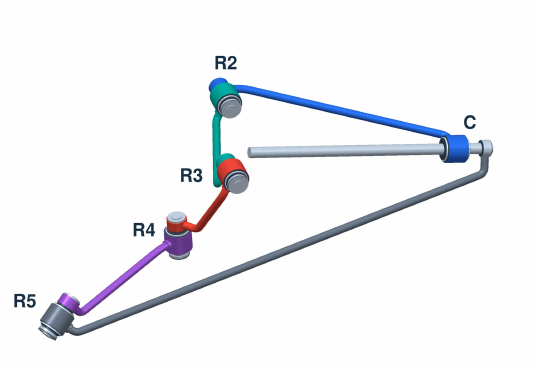}
    \includegraphics[width=0.3\linewidth]{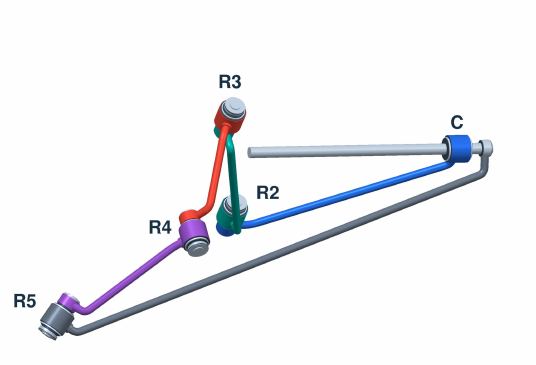}
    \caption{Nine real configurations of a $C4R$ linkage (hybrid of
a planar linkage and a spherical four-bar
linkage)}
    \label{fig:ex4}
\end{figure}

\begin{example}\label{ex:crrrr_case4_spherical}
The following $C4R$ linkage is obtained from a hybrid of
a planar linkage and a spherical four-bar
linkage \citeP{Waldron1968Hybrid} by combining the
revolute joint $h_0$ and the adjacent prismatic joint
$h_1$ into a cylindrical joint $C$.
The combination of a planar $PRR$ subchain and a
spherical $RRR$ subchain also appears in
\citeP[Table~2, No.~20]{MavroidisRoth1993NewManipulators}.
	\begin{align*}
		h_0 &=\ii,\\
		h_1 &=\eps\ii,\\
		h_2 &=\kk-2\eps\jj,\\
		h_3 &=\kk-\eps\jj,\\
		h_4 &=\jj,\\
		h_5 &=\frac{\ii+\jj+\kk}{\sqrt{3}}.
	\end{align*}
The only parallel pair of adjacent axes is $h_2\parallel h_3$. Thus,
after reversing the cyclic order, the linkage belongs to
Case~(\ref{item:only_one_parallel}).  Since $h_1\perp h_2$ and
$h_2\parallel h_3$, $(h_1,h_2,h_3)$ is a planar $PRR$ subchain.  The
axes of $h_4,h_5,h_0$ intersect at the origin, so $(h_4,h_5,h_0)$ is a
spherical $RRR$ subchain with $l_{4,5,0}=4$, see nine configurations in Figure~\ref{fig:ex4} and bond diagram in Figure~\ref{fig:crrrr-rr-parallel}.
\end{example}

\begin{figure}[H]
	\centering
	\captionsetup{font=small}
	\resizebox{\linewidth}{!}{%
	\begin{tikzpicture}[scale=1.45]
		\def\R{1.2}

		\def\drawCRRRR#1#2{%
			\foreach \i/\ang in {
				1/-120, 2/-60, 3/0, 4/60, 5/120, 6/180
			} {
				\coordinate (#1O\i) at (\ang:\R);
			}

			\draw[line width=1.5pt]
			(#1O1) -- (#1O2) -- (#1O3) -- (#1O4) -- (#1O5) -- (#1O6) -- cycle;

			\foreach \i in {1,2,3,4,5,6} {
				\draw[fill=white, thick] (#1O\i) circle (1pt);
			}

			\path (#1O1) -- (#1O2) node[midway] (#1H1) {};
			\path (#1O2) -- (#1O3) node[midway] (#1H2) {};
			\path (#1O3) -- (#1O4) node[midway] (#1H3) {};
			\path (#1O4) -- (#1O5) node[midway] (#1H4) {};
			\path (#1O5) -- (#1O6) node[midway] (#1H5) {};
			\path (#1O6) -- (#1O1) node[midway] (#1H0) {};

			\node[below] at (#1H1) {$h_1=P$};
			\node[right] at (#1H2) {$h_2$};
			\node[right] at (#1H3) {$h_3$};
			\node[above] at (#1H4) {$h_4$};
			\node[left] at (#1H5) {$h_5$};
			\node[left] at (#1H0) {$h_0$};

			\node[below left]  at (#1O1) {$o_0$};
			\node[below right] at (#1O2) {$o_1$};
			\node[right]       at (#1O3) {$o_2$};
			\node[above right] at (#1O4) {$o_3$};
			\node[above left]  at (#1O5) {$o_4$};
			\node[left]        at (#1O6) {$o_5$};

			\def\drawCRRRRbond##1##2##3{%
				\pgfmathsetmacro{\firstdirection}{mod(60*(##1-1)+360,360)}%
				\pgfmathsetmacro{\seconddirection}{mod(60*(##2-1)+360,360)}%
				\foreach \k in {1,...,##3} {%
					\pgfmathsetmacro{\bondoffset}{(\k-(##3+1)/2)*3.2}%
					\pgfmathsetmacro{\oppositeoffset}{-\bondoffset}%
					\draw[thick]
					([shift={(\firstdirection:\bondoffset pt)}]#1H##1.center) --
					([shift={(\seconddirection:\oppositeoffset pt)}]#1H##2.center);
				}%
			}

			\ifcase#2\relax
			\or
				\foreach \d in {1.1,3.3} {
					\draw[thick] ([shift={(300:\d pt)}]#1H0.center)
						to[out=30,in=150] ([shift={(240:\d pt)}]#1H2.center);
					\draw[thick] ([shift={(120:\d pt)}]#1H0.center) --
						([shift={(120:\d pt)}]#1H3.center);
					\draw[thick] ([shift={(0:\d pt)}]#1H1.center)
						to[out=90,in=210] ([shift={(300:\d pt)}]#1H3.center);
					\draw[thick] ([shift={(180:\d pt)}]#1H1.center) --
						([shift={(180:\d pt)}]#1H4.center);
					\draw[thick] ([shift={(60:\d pt)}]#1H2.center) --
						([shift={(60:\d pt)}]#1H5.center);
				}
			\or
				\drawCRRRRbond{0}{2}{2}
				\drawCRRRRbond{1}{4}{4}
				\drawCRRRRbond{3}{5}{4}
			\or
      \drawCRRRRbond{0}{4}{3} 
      \drawCRRRRbond{1}{3}{4} 
      \drawCRRRRbond{2}{5}{4} 
			\fi
		}

		\begin{scope}[shift={(-3.5,0)}]
			\drawCRRRR{CRL}{1}
			\node[font=\footnotesize,align=center] at (0,-1.78) {\phantomsubcaption\label{fig:crrrr-vertical-darboux}(\thesubfigure) Case~(\ref{item:3+2}):\\ $C_{\parallel}R_{\parallel}R_{\parallel}$--$R_{\parallel}R_{\parallel}$};
		\end{scope}
		\begin{scope}
			\drawCRRRR{CRM}{2}
			\node[font=\footnotesize,align=center] at (0,-1.78) {\phantomsubcaption\label{fig:crrrr-cr-rrr}(\thesubfigure) Case~(\ref{item:2+3}):\\ $C_{\parallel}R_{\parallel}$--$R_{\parallel}R_{\parallel}R_{\parallel}$};
		\end{scope}
		\begin{scope}[shift={(3.5,0)}]
			\drawCRRRR{CRR}{3}
			\node[font=\footnotesize,align=center] at (0,-1.78) {\phantomsubcaption\label{fig:crrrr-rr-parallel}(\thesubfigure) Case~(\ref{item:only_one_parallel}):\\ planar and spherical};
		\end{scope}
	\end{tikzpicture}}
\caption{Bond diagrams of three $C4R$
linkages.} 
\label{fig:crrrr-examples}
\end{figure}


\subsection{Sufficient conditions for \texorpdfstring{$C4R$}{C4R} linkages}

We first derive a sufficient condition for mobility in
Cases~(\ref{item:3+2}) and (\ref{item:2+3}) of
Theorem~\ref{thm:classification_of_CRRRR}.
For Case~(\ref{item:only_one_parallel}), we show that
if both $h_0$ and $h_1$ move, then $L$ consists of a
planar $PRR$ subchain and a Bennett or spherical $RRR$
subchain. We then give a sufficient condition for mobility
when the $RRR$ subchain is spherical.

\begin{theorem}\label{thm:Case2_and_Case3_of_CRRRR}
Let $L$ be a closed $C4R$ linkage with the axis arrangement of
Case~(\ref{item:3+2}) or Case~(\ref{item:2+3}) in
Theorem~\ref{thm:classification_of_CRRRR}.
If
\[
\dim_{\RR}\operatorname{span}_{\RR}
\{h_0,\ldots,h_5\}=5,
\]
then $L$ has mobility at least one.


\end{theorem}


\begin{proof}
We first consider Case~(\ref{item:3+2}).
Let $K$ be the configuration set of $L$, let $u$ be the unit direction
of $C, h_2, h_3$, and let $v$ be the direction of $h_4, h_5$.

The primal part of the closure equation $m_0m_1m_2m_3m_4m_5 \equiv 1$ is
\begin{equation}
\label{eq:uv_closure}
(t_0-u)t_1(t_2-u)(t_3-u)\equiv 
(t_5+v)(t_4+v).
\end{equation}
Since $u\nparallel v$, we have $\operatorname{span}_{\RR}\{1,u\}\cap
\operatorname{span}_{\RR}\{1,v\}=\RR$. Thus the coefficients
of $u$ and $v$ in Eq.~\eqref{eq:uv_closure} are zero, which gives
two equations
\begin{equation}
\begin{split}
\label{eq:uv_coeff}
&F_1(t_0,\ldots,t_5) = t_1(t_0t_2+t_2t_3+t_0t_3-1)=0,\\
&F_2(t_0,\ldots,t_5) = t_4+t_5=0.
\end{split}
\end{equation}

On the open set where all joint factors have non-zero norm,
the two equations in \eqref{eq:uv_coeff} make the primal part of
$m_0m_1m_2m_3m_4m_5$ a non-zero scalar.
Then the Study condition implies that the scalar part of the dual part
vanishes.  The dual part of the closure equation
$m_0m_1m_2m_3m_4m_5\equiv1$ is
\[
F_3\, \ii + F_4\, \jj + F_5\, \kk = 0, 
\]
where the coefficients $F_3,F_4,F_5$ are polynomials in the
parameters $t_0,\ldots, t_5$.
Consequently, the closure condition yields three more
equations:
\begin{equation*}
\label{eq:dual_coeff}
F_3(t_0,\ldots,t_5)=0, \quad
F_4(t_0,\ldots,t_5)=0, \quad
F_5(t_0,\ldots,t_5)=0.
\end{equation*}
Conversely, the five equations $F_1=0,\ldots,F_5=0$ imply
that $m_0m_1\cdots m_5$ is a nonzero real scalar.
Hence the five equations are equivalent to the
closure condition.

In a sufficiently small neighborhood of the initial configuration, 
we use local coordinates
$x_i=1/t_i$ for $i=0,\ldots,5$ and represent each joint factor by
$1-x_i h_i$.  We retain the notation $F_1,\ldots,F_5$ for the
corresponding polynomials in local coordinates.  Let $a,b,c_1,c_2,c_3$
denote the linear parts of $F_1,F_2,F_3,F_4,F_5$, respectively.

The constant and linear terms of the primal parts
of $m_0m_1m_2m_3$ and $m_4m_5$ are $1-au$ and
$1-bv$, respectively.
Then the linear part of the closure
product is
\[
-\sum_{i=0}^5 x_i h_i
=-au-bv+\eps(c_1\ii+c_2\jj+c_3\kk).
\]
The linear independence of $u$ and $v$ implies that
\[
\sum_{i=0}^5 x_i h_i=0
\quad\Longleftrightarrow\quad
a=b=c_1=c_2=c_3=0.
\]
Hence the rank of the Jacobian of $F_1,\ldots,F_5$ at the origin
equals the real dimension of $\operatorname{span}_{\RR} \{h_0,\ldots,h_5\}$, which is $5$ by hypothesis. 
By the real implicit function theorem, $K$ is locally a
one-dimensional manifold. Thus $L$ has mobility at least one.

The proof of Case~(\ref{item:2+3}) is analogous.
\end{proof}

\begin{remark}\label{rmk:dimension_not_necessary}
The dimension condition in
Theorem~\ref{thm:Case2_and_Case3_of_CRRRR} is sufficient
but not necessary for mobility.
For the linkage in Example~\ref{ex:C4R_case_iii}, we have
\[
\operatorname{span}_{\RR}\{h_0,\ldots,h_5\}
=\operatorname{span}_{\RR}\{\kk,u,\eps\jj,\eps\kk\},
\]
which has dimension four.
A fully active motion is given by
\[
t_0=t_3=t_5=t,\qquad
t_1=-\frac{t^2+1}{6},\qquad
t_2=-t,\qquad
t_4=\frac{1-t^2}{2t}.
\]
Indeed, direct substitution yields
\[
m_0m_1m_2m_3m_4m_5
=-\frac{(t^2+1)^4}{12t}\equiv 1
\]
for every $t\in\RR\setminus\{0\}$.
\end{remark}

\begin{theorem} \label{thm:CRRRR_Case4_necessary}
Let $L$ be a closed $C4R$ linkage satisfying
Case~(\ref{item:only_one_parallel}) in
Theorem~\ref{thm:classification_of_CRRRR}.
We reverse the cyclic order to $(C,h_5,h_4,h_3,h_2)$ and
relabel $h_5,h_4,h_3,h_2$ as $h_2,h_3,h_4,h_5$, respectively.
The unique parallel pair of adjacent axes is then
$h_2\parallel h_3$.
Assume that both $h_0$ and $h_1$ move.
Then $(h_1,h_2,h_3)$ is a planar $PRR$ subchain with
$h_1\perp h_2$, and $(h_4,h_5,h_0)$ is a Bennett or spherical
$RRR$ subchain.
\end{theorem}


\begin{proof}
We denote the primal part of $h_0$ by $u$ and a common unit
direction of $h_2,h_3$ by $v$.
For $i\in\{0,2,3,4,5\}$, let $p_i$ be the primal part of
$h_i$, and let $A_i=t_i-p_i$ be the primal part of $m_i$.
The prismatic factor is $m_1=t_1-\eps u$.
The closure condition gives
\[
\overline{m_0}\,\overline{m_5}\,\overline{m_4}
=Q+\eps D
\equiv m_1m_2m_3,
\]
where $Q$ and $D$ are the primal and dual parts of
$\overline{m_0}\,\overline{m_5}\,\overline{m_4}$, respectively.
Since $h_1$ moves, Fact~(\ref{item:moving-joint-bond}) provides a bond
$\beta$ attached to $h_1$, with $t_1(\beta)=0$.  We first prove that
$Q(\beta)\ne0$.

The closure condition also gives
\[
m_0m_1m_2
\equiv
\overline{m_5}\,\overline{m_4}\,\overline{m_3}.
\]
Since $t_1(\beta)=0$ and $h_0\nparallel h_2$,
\[
m_0(\beta)m_1(\beta)m_2(\beta)
=-\eps u\,A_0(\beta)A_2(\beta)\ne0.
\]
The left-hand product is non-zero and has zero primal part
at $\beta$, so the right-hand product has zero primal part
at $\beta$.
Taking the conjugate of the right-hand product at $\beta$ gives
\[
A_3(\beta)A_4(\beta)A_5(\beta)=0.
\]

Suppose that $A_4(\beta)$ is not invertible.
If either $A_3(\beta)$ or $A_5(\beta)$ is invertible, cancellation gives
$A_4(\beta)A_5(\beta)=0$ or $A_3(\beta)A_4(\beta)=0$.
Otherwise, all three factors have zero norm, and
Lemma~\ref{lem:abc} implies that
$A_4(\beta)A_5(\beta)=0$ or $A_3(\beta)A_4(\beta)=0$.
Thus $h_3\parallel h_4$ or $h_4\parallel h_5$, which is contradictory
to the hypothesis.
Therefore, $A_4(\beta)$ is invertible.
Since $h_0\nparallel h_5$, we obtain
\[
Q(\beta)
=\overline{A_0(\beta)}\,
 \overline{A_5(\beta)}\,
 \overline{A_4(\beta)}
\ne0.
\]
Let $V=\operatorname{span}_{\CC}\{1,v\}$, and let $W=V^\perp$.
By the parallelism $h_2\parallel h_3$ and the Study conditions
for $h_2,h_3$, the product $m_2m_3$ has the form
\[
m_2m_3=B+\eps E,\qquad B\in V,\quad E\in W.
\]
Consequently,
\[
m_1m_2m_3=t_1B+\eps(t_1E-uB).
\]
At every configuration, the closure relation gives
$Q=\lambda t_1B$ and $D=\lambda(t_1E-uB)$ for some nonzero
scalar $\lambda$.

We denote the orthogonal projection onto $V$ by $\pi_V$.
The decomposition $u=(u\cdot v)v+u_\perp$, with
$u_\perp\perp v$, implies that $\pi_V(uB)=(u\cdot v)vB$.
Since $E\in W$, we have
\[
\pi_V(D)=-\lambda(u\cdot v)vB.
\]
Multiplication by $t_1$ and substitution of $Q=\lambda t_1B$
yield
\[
t_1\pi_V(D)=-(u\cdot v)v\,Q.
\]
The equation $t_1\pi_V(D)+(u\cdot v)v\,Q=0$ is a polynomial
relation on the configuration set and therefore also holds
at $\beta$.
Since $t_1(\beta)=0$,
\[
(u\cdot v)v\,Q(\beta)=0.
\]
The quaternion $v$ is invertible and $Q(\beta)\ne0$,
so $u\cdot v=0$.
Hence $h_1\perp h_2$, and $(h_1,h_2,h_3)$ is a planar
$PRR$ subchain.

To show that $h_4,h_5,h_0$ form a Bennett or spherical
triple, we prove that $l_{4,5,0}<8$.
Since $h_0$ moves, there exists a bond $\gamma$ attached
to $h_0$, with $t_0(\gamma)=\pm\mathrm{i}$.
Since $u\perp v$, we have $uq\in W$ for all
$q\in V$ and $uq\in V$ for all $q\in W$.
The relations $Q=\lambda t_1B$ and
$D=\lambda(t_1E-uB)$ therefore imply $Q\in V$ and $D\in W$
on the configuration set.
The conditions $Q\in V$ and $D\in W$ are polynomial
conditions on the joint parameters and hence also hold
at $\gamma$.

Since $m_0(\gamma)\overline{m_0(\gamma)}=0$, the definition
of $Q+\eps D$ implies that
\begin{equation}
\label{eq:mgamma}
m_0(\gamma)\bigl(Q(\gamma)+\eps D(\gamma)\bigr)=0.
\end{equation}
The primal part of the left-hand side of \eqref{eq:mgamma}
is $(t_0(\gamma)-u)Q(\gamma)$ and therefore equals zero. Hence
\[
t_0(\gamma)Q(\gamma)=uQ(\gamma).
\]
We have $t_0(\gamma)Q(\gamma)\in V $ and $uQ(\gamma)\in W$.
Since $V\cap W=\{0\}$ and $t_0(\gamma)\ne0$,
we obtain $Q(\gamma)=0$.

The dual part of \eqref{eq:mgamma} then reduces
to $t_0(\gamma)D(\gamma)=uD(\gamma)$.
Now $t_0(\gamma)D(\gamma)\in W$ and $uD(\gamma)\in V$,
so $D(\gamma)=0$ by the same argument.
Therefore,
\[
m_4(\gamma)m_5(\gamma)m_0(\gamma)
=\overline{Q(\gamma)+\eps D(\gamma)}=0.
\]
Expanding the product yields a nontrivial linear relation
among the eight generators of $L_{4,5,0}$, so $l_{4,5,0}<8$.
By Theorem~\ref{thm:bond_theory}, the only possibilities are
$l_{4,5,0}=4$ and $l_{4,5,0}=6$, corresponding to a spherical
or Bennett triple, respectively.

\end{proof}

\begin{theorem}\label{thm:CRRRR_Case4_sufficent_spherical}
Let $L$ be a closed $C4R$ linkage.
Assume that $(h_1,h_2,h_3)$ is a planar $PRR$ subchain
and $(h_4,h_5,h_0)$ is a spherical $RRR$ subchain.
If
\[
\dim_{\RR}\operatorname{span}_{\RR}
\{h_0,\ldots,h_5\}=5,
\]
then $L$ has mobility at least one.
\end{theorem}
\begin{proof}
The $P5R$ chain $(h_1,h_2,h_3,h_4,h_5,h_0)$ satisfies
the hypotheses of Lemma~\ref{Lem:P5R_Planar_Spherical}
and has the same mobility as $L$.
Hence $\operatorname{mobility}(L)\geq1$.
\end{proof}

\begin{remark}
In Case~(\ref{item:all_parallel}), the prismatic joint is
fixed, and $L$ reduces to a planar $5R$ linkage.
In Case~(\ref{item:only_one_parallel}), if both $h_0$ and
$h_1$ move, Theorem~\ref{thm:CRRRR_Case4_necessary} shows
that $L$ consists of a planar $PRR$ subchain and a Bennett
or spherical $RRR$ subchain.
By Theorems~\ref{thm:Case2_and_Case3_of_CRRRR} and
\ref{thm:CRRRR_Case4_sufficent_spherical}, the condition
$
\dim_{\RR}\operatorname{span}_{\RR}\{h_0,\ldots,h_5\}=5
$
is sufficient for mobility at least one in
Cases~(\ref{item:3+2}) and~(\ref{item:2+3}) and in the
planar--spherical case of
Case~(\ref{item:only_one_parallel}).

We do not give a complete classification of the $C4R$
linkages in Case~(\ref{item:only_one_parallel}) with a
planar $PRR$ subchain and a Bennett $RRR$ subchain.
We give two examples of this case. The first example is taken from the
literature. The second example illustrates the
construction presented in Algorithm~\ref{alg:P5R_construction},
which, to the best of our knowledge, is new.
    
    
\end{remark}

\begin{figure}
    \centering
    \includegraphics[width=0.3\linewidth]{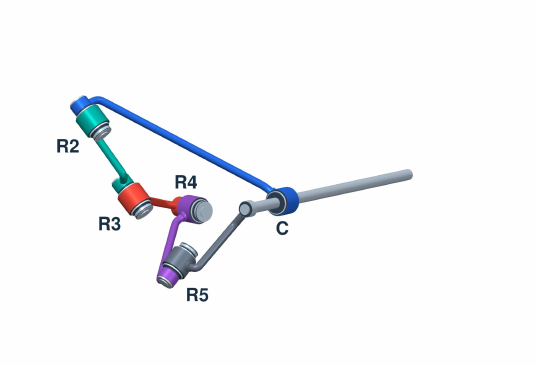}
    \includegraphics[width=0.3\linewidth]{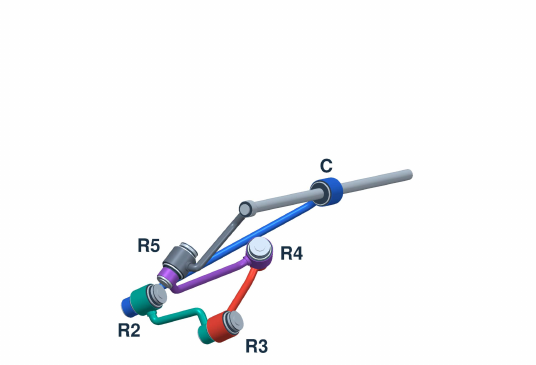}
    \includegraphics[width=0.3\linewidth]{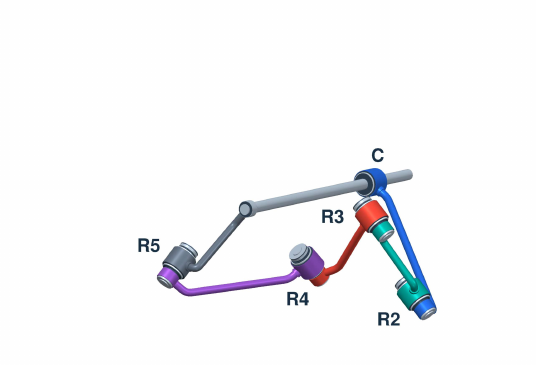}
    \includegraphics[width=0.3\linewidth]{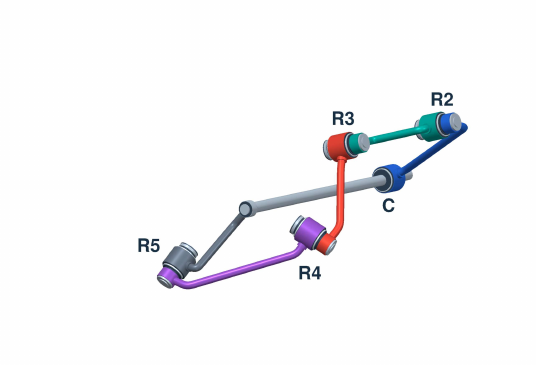}
    \includegraphics[width=0.3\linewidth]{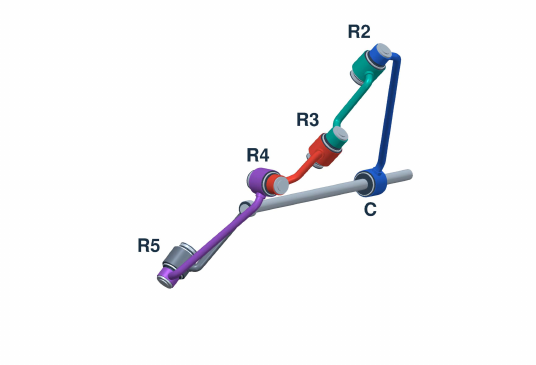}
    \includegraphics[width=0.3\linewidth]{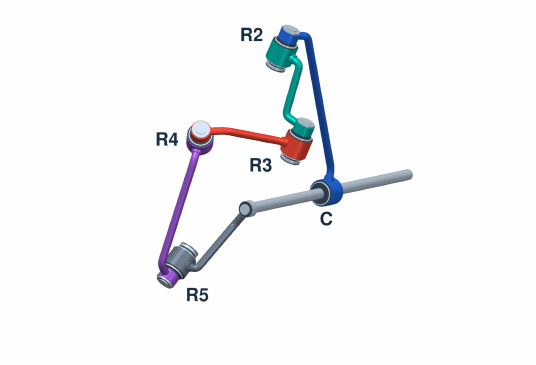}
    \includegraphics[width=0.3\linewidth]{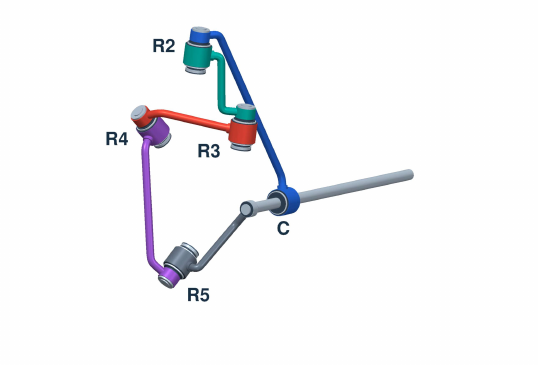}
    \includegraphics[width=0.3\linewidth]{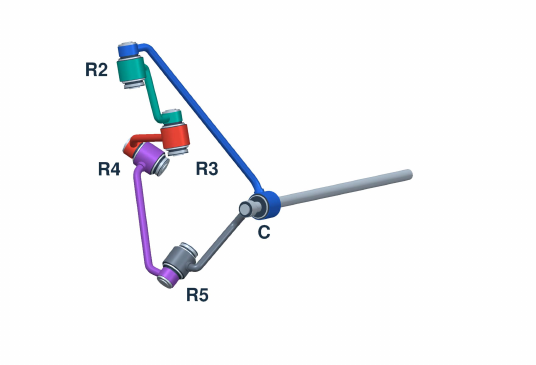}
    \includegraphics[width=0.3\linewidth]{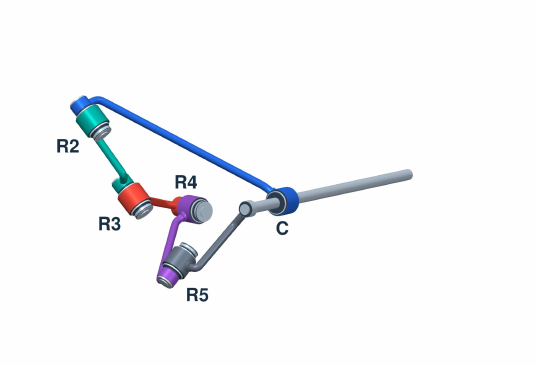}
    \caption{Nine real configurations of a $C4R$ linkage (hybrid of a planar linkage and a Bennett linkage)}
    \label{fig:ex5}
\end{figure}

\begin{example}\label{ex:crrrr-planar-bennett_1}
The $C4R$ linkage described by Denavit--Hartenberg parameters
in \citeP[Section~3.3.1]{MavroidisRoth1995Revised}
belongs to Case~(\ref{item:only_one_parallel}) and satisfies
$d(0,3)=2$, see nine configurations in Figure~\ref{fig:ex5} and bond diagram in Figure~\ref{fig:crrrr-planar-bennett-degree2}.
A dual quaternion representation is
	\begin{align*}
		h_0 &=\ii,\\
		h_1 &=\eps\ii,\\
		h_2 &=\kk+\eps(\ii-2\jj),\\
		h_3 &=\kk+\eps(2\ii-\jj),\\
		h_4 &=\frac{-\ii+2\jj-2\kk}{3}
		      -\frac{\eps(4\ii+4\jj+2\kk)}{9},\\
		h_5 &=\frac{-2\ii-2\jj-\kk}{3}
		      +\frac{\eps(-5\ii+4\jj+2\kk)}{9}.
	\end{align*}
\end{example}

Mavroidis and Roth~\citeP{MR94} investigated a related family of $P5R$ linkages
consisting of a planar $PRR$ chain and a Bennett $3R$ chain (see Example~\ref{ex:crrrr-planar-bennett_1}). 
Our construction combines a special Goldberg $5R$ linkage and a planar
$P4R$ linkage of mobility two along a common $2R$ chain with parallel
axes of unit direction $u$ (see Algorithm~\ref{alg:P5R_construction}). 
The Goldberg linkage constrains the relative motion of the end links
of this chain to a conic $\mathcal C$ in the Study quadric. The two
shared joint angles serve as local coordinates for the $P4R$ linkage,
so it can follow $\mathcal C$ locally. Matching the two motions along
$\mathcal C$ and removing the common $2R$ chain yields a $P5R$
linkage. The specialization $p\parallel w$, where $p$ is the prismatic
direction and $w$ is the direction of the neighboring revolute axis 
$h_0$, gives a $C4R$ linkage.
Since Step~\ref{step:P5R_slide} requires $p\perp u$, this specialization
is possible only if $w\perp u$.

\begin{algorithm}[htpb]
    \caption{Constructing a $P5R$ linkage from a special Goldberg $5R$ linkage}
    \label{alg:P5R_construction}
    \begin{description}[
        style=multiline,
        leftmargin=5em,
        labelwidth=4.5em,
        labelsep=0.5em,
        itemsep=0pt,
        parsep=0pt,
        topsep=3pt
    ]
        \item[Input] A Goldberg linkage $L_G=(h_4,h_5,h_0,g_b,g_a)$
        with distinct neighboring parallel axes $g_a,g_b$ of joint length one.
The joint parameters of $g_a$ and $g_b$ both have degree
one on the same irreducible component of the configuration
curve.
        \item[Output] A mobile $P5R$ linkage $L=(h_0,h_1,h_2,h_3,h_4,h_5)$
        with $h_2\parallel h_3$.
    \end{description}
    \begin{enumerate}[
        label=Step~\arabic*.,
        ref=\arabic*,
        leftmargin=*,
        itemsep=3pt,
        parsep=0pt
    ]
        \item\label{step:P5R_axes}
        Orient the parallel axes alike and write
        $g_a=u+\eps a$, $g_b=u+\eps b$, where $u^2=-1$ and $a,b\perp u$.

        \item\label{step:P5R_conic}
        Traverse the common chain in the order $(g_a,g_b)$.
        Write the known Goldberg relation between the half-angle tangents
        as $x=t$, $y=\alpha t/(1+\beta t)$, $\alpha\ne0$, with the reference
        pose at $t=0$. The coupling conic is
        \[
           \mathcal C:\quad [G(t)]=[(1+t g_a)(1+\beta t+\alpha t g_b)] .
        \]

        \item\label{step:P5R_slide}
        Choose a unit vector $p\perp u$ and set $h_1=\eps p$.
        For generic choices of $q_2,q_3\in u^\perp$ with
        $p\times(q_2-q_3)\ne0$, set
        \[
            h_2=u+\eps q_2,\qquad h_3=u+\eps q_3.
        \]

        \item\label{step:P5R_planar}
        Form the planar linkage $L_P=(h_1,h_2,h_3,g_a,g_b)$ of mobility two.
        Let its $2R$ chain follow $\mathcal C$.

        \item\label{step:P5R_merge}
        Identify $(g_a,g_b)$ in $L_P$ with $(g_b,g_a)$ in $L_G$ in reverse
        order. Remove the common chain and its intermediate link to obtain $L$.
    \end{enumerate}
\end{algorithm}

The two degree-one joint parameters are related by a projectivity.
Since $1,g_a,g_b,g_ag_b$ are independent, the quadratic $G(t)$ parametrizes
a nonsingular conic. The condition $p\times(q_2-q_3)\ne0$ in Step~3
makes the three $PRR$ twists linearly independent. The implicit function
theorem then gives local mobility $5-3=2$ for $L_P$, with the two
shared angles as local coordinates.
For the products $F$ of $(h_1,h_2,h_3)$ and $M$ of $(h_4,h_5,h_0)$,
closure up to real scale gives
\[
        FG\sim1,\qquad MG^{-1}\sim1
        \quad\Longrightarrow\quad FM\sim1 .
\]
Thus the two remaining chains close along $\mathcal C$.

\medskip
\textbf{Full activity.}
At a regular Goldberg pose with all joints moving, put
$\omega=1+\alpha,\ m=a+\alpha b,\ \Delta=q_2-q_3$.
Choose $p,q_2,q_3$ in Step~3 so that
\[
 p\times(m-\omega q_i)\ne0\quad(i=2,3),\qquad
 \Delta\times(m-\omega q_3)\ne0 .
\]
These tests keep the conic tangent $\omega u+\eps m$ outside the span of
each pair of planar joint twists. Thus all three joints of the $PRR$
chain move at the reference pose.

\medskip

\begin{figure}
    \centering
    \includegraphics[width=0.3\linewidth]{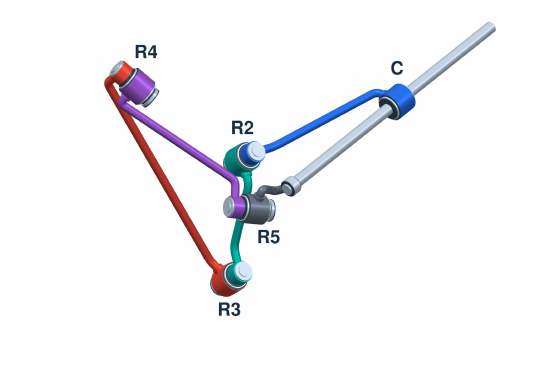}
    \includegraphics[width=0.3\linewidth]{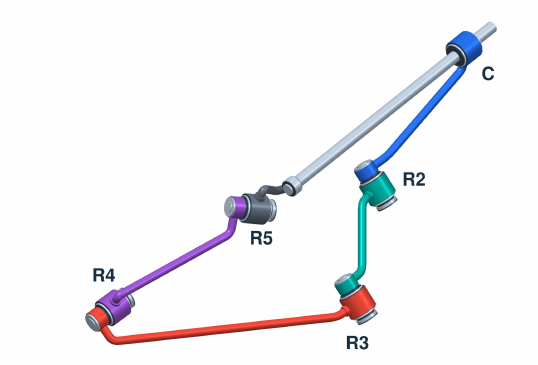}
    \includegraphics[width=0.3\linewidth]{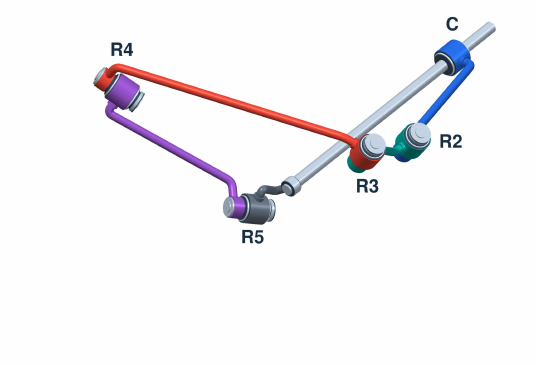}
    \includegraphics[width=0.3\linewidth]{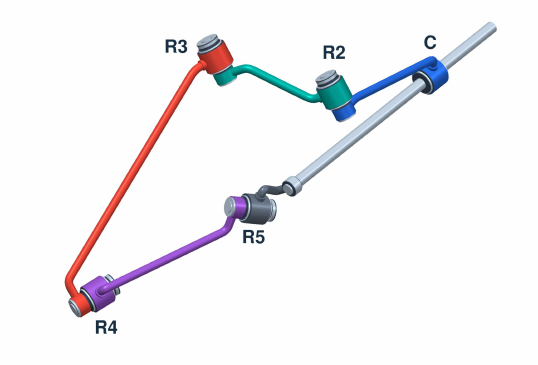}
    \includegraphics[width=0.3\linewidth]{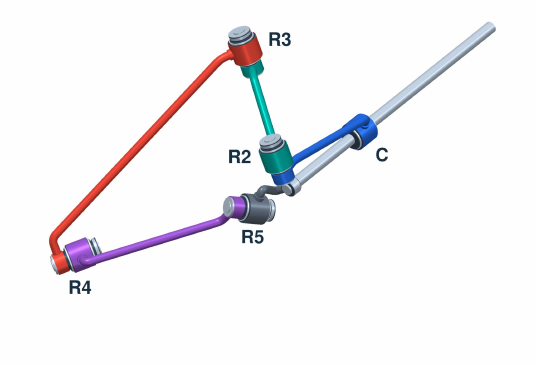}
    \includegraphics[width=0.3\linewidth]{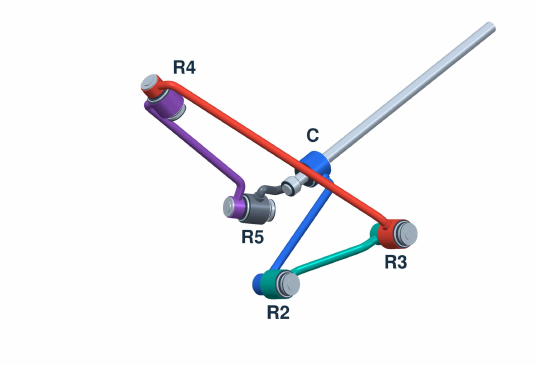}
    \includegraphics[width=0.3\linewidth]{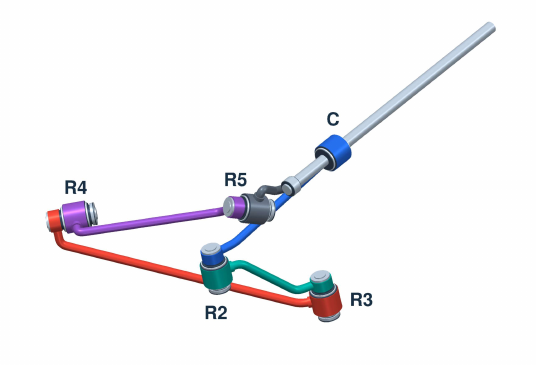}
    \includegraphics[width=0.3\linewidth]{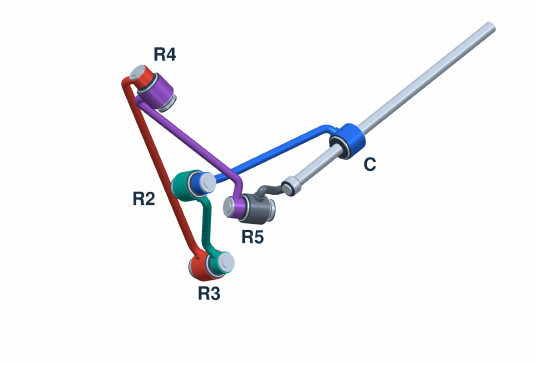}
    \includegraphics[width=0.3\linewidth]{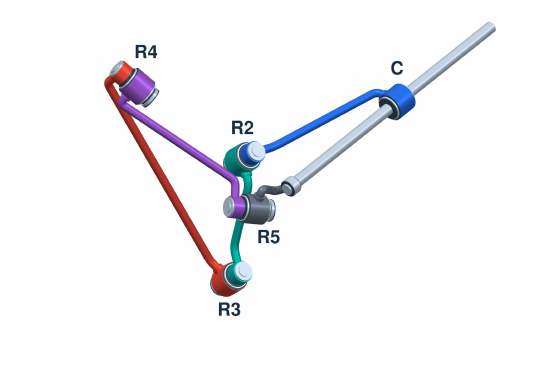}
    \caption{Nine real configurations of a $C4R$ linkage (hybrid of a planar linkage and a Goldberg $5R$ linkage)}
    \label{fig:ex6}
\end{figure}

\begin{example}\label{ex:crrrr-planar-bennett_2}
The following joint quaternions define a $C4R$ linkage
in Case~(\ref{item:only_one_parallel}) with $d(0,3)=4$, see nine configurations in Figure~\ref{fig:ex6} and bond diagram in Figure~\ref{fig:crrrr-planar-bennett-degree4}:
	\begin{align*}
		h_0 &=\kk,\\
		h_1 &=\eps\kk,\\
		h_2 &=\ii+\eps(\jj+\kk),\\
		h_3 &=\ii-\eps\kk,\\
		h_4 &=\frac{24\jj+7\kk}{25},\\
		h_5 &=\frac{3\jj+4\kk}{5}
		+\frac{\eps(12\jj-9\kk)}{25}.
	\end{align*}
Algorithm~\ref{alg:P5R_construction} produces the linkage from the
Goldberg linkage $L_G=(h_4,h_5,h_0,g_b,g_a)$,
where
\[
g_a=\ii-\frac{\eps(24\jj+7\kk)}{25},
\qquad
g_b=\ii-\eps\kk.
\]
To verify that $L_G$ is a Goldberg linkage, let
\[
r=\frac{-20\ii+12\jj-9\kk}{25}
  +\frac{\eps(48\jj+64\kk)}{125}
\]
and set
\[
x=\frac{-4s}{5-3s},\qquad
y=\frac{4s}{5+3s}.
\]
Direct multiplication yields
\[
\begin{aligned}
(1-xg_a)(1-sh_4)(1-xh_5)
  &=(1+x^2)(1-sr),\\
(1+yh_5)(1-sh_0)(1-yg_b)
  &=(1+y^2)(1+sr).
\end{aligned}
\]
Thus $(g_a,h_4,h_5,r)$ and $(h_5,h_0,g_b,r)$
are Bennett linkages.
Removing the common joint $r$ and combining the two
rotations about $h_5$ yields the Goldberg linkage $L_G$.
Since $y=-x/(1-\frac32 x)$, the parameters in
Step~\ref{step:P5R_conic} are $\alpha=-1$ and
$\beta=-3/2$.
\end{example}

In Examples~\ref{ex:crrrr-planar-bennett_1}
and~\ref{ex:crrrr-planar-bennett_2}, the subchain
$(h_1,h_2,h_3)$ is planar, and $(h_4,h_5,h_0)$ is a
Bennett triple with $l_{4,5,0}=6$.

\begin{figure}[htbp]
	\centering
	\captionsetup{font=small}
	\begin{tikzpicture}[scale=1.45]
		\def\R{1.2}

		\def\drawPlanarBennett#1#2{%
			\foreach \i/\ang in {1/-120,2/-60,3/0,4/60,5/120,6/180} {
				\coordinate (#1O\i) at (\ang:\R);
			}
			\draw[line width=1.5pt]
				(#1O1) -- (#1O2) -- (#1O3) -- (#1O4) -- (#1O5) -- (#1O6) -- cycle;
			\foreach \i in {1,2,3,4,5,6} {
				\draw[fill=white, thick] (#1O\i) circle (1pt);
			}

			\path (#1O1) -- (#1O2) node[midway] (#1H1) {};
			\path (#1O2) -- (#1O3) node[midway] (#1H2) {};
			\path (#1O3) -- (#1O4) node[midway] (#1H3) {};
			\path (#1O4) -- (#1O5) node[midway] (#1H4) {};
			\path (#1O5) -- (#1O6) node[midway] (#1H5) {};
			\path (#1O6) -- (#1O1) node[midway] (#1H0) {};

			\node[below] at (#1H1) {$h_1=P$};
			\node[right] at (#1H2) {$h_2$};
			\node[right] at (#1H3) {$h_3$};
			\node[above] at (#1H4) {$h_4$};
			\node[left] at (#1H5) {$h_5$};
			\node[left] at (#1H0) {$h_0$};

			\node[below left]  at (#1O1) {$o_0$};
			\node[below right] at (#1O2) {$o_1$};
			\node[right]       at (#1O3) {$o_2$};
			\node[above right] at (#1O4) {$o_3$};
			\node[above left]  at (#1O5) {$o_4$};
			\node[left]        at (#1O6) {$o_5$};

			\foreach \first/\second/\multiplicity in {0/4/2,1/3/#2,2/5/#2} {
				\pgfmathsetmacro{\firstdirection}{mod(60*(\first-1)+360,360)}
				\pgfmathsetmacro{\seconddirection}{mod(60*(\second-1)+360,360)}
				\foreach \k in {1,...,\multiplicity} {
					\pgfmathsetmacro{\bondoffset}{(\k-(\multiplicity+1)/2)*3.2}
					\pgfmathsetmacro{\oppositeoffset}{-\bondoffset}
					\draw[thick]
						([shift={(\firstdirection:\bondoffset pt)}]#1H\first.center) --
						([shift={(\seconddirection:\oppositeoffset pt)}]#1H\second.center);
				}
			}
		}

		\begin{scope}[shift={(-1.8,0)}]
			\drawPlanarBennett{L}{2}
			\node[font=\small] at (0,-1.7) {\phantomsubcaption\label{fig:crrrr-planar-bennett-degree2}(\thesubfigure) 
$d(0,3)=2$};
		\end{scope}
		\begin{scope}[shift={(1.8,0)}]
			\drawPlanarBennett{R}{4}
			\node[font=\small] at (0,-1.7) {\phantomsubcaption\label{fig:crrrr-planar-bennett-degree4}(\thesubfigure) 
$d(0,3)=4$};
		\end{scope}
	\end{tikzpicture}
	\caption{Case~(\ref{item:only_one_parallel}): planar and Bennett}
	\label{fig:crrrr-planar-bennett}
\end{figure}

\section{Concluding remarks}

We use bond theory to study the mobility of $P4R$, $P5R$, and $C4R$
linkages. For fully active $P4R$ linkages, we derive necessary and
sufficient geometric conditions for mobility one and determine the
corresponding bond diagram. For $P5R$ linkages with an active
prismatic joint, we derive necessary conditions on the prismatic
direction and the parallelism of consecutive revolute axes.
Decomposing the cylindrical joint of a $C4R$ linkage into a revolute
joint and a prismatic joint yields a $P5R$ linkage.  We apply the
results for $P5R$ linkages to classify fully active $C4R$ linkages
according to the parallelism of adjacent joint axes.

\section{Summary of geometric conditions and mobility of five-bar
and \texorpdfstring{$P5R$}{P5R} linkages}

Table~\ref{tab:five-linkage-results} summarizes the geometric conditions and mobility results for five-bar and $P5R$ linkages.
The entries for $5R$, $P4R$, $2P3R$, and $3P2R$ concern fully active linkages.
The $2P3R$ and $3P2R$ entries concern linkages with
nonconstant joint parameters, distinct adjacent $R$-joint
axes, and nonparallel adjacent $P$-joint directions.
In the $C4R$ entries, $h_0$ and $h_1$ represent the
revolute and prismatic parts of the cylindrical joint
$C$, respectively.
Up to equivalence, fully active $C4R$ linkages fall
into Cases~(\ref{item:3+2}), (\ref{item:2+3}), and
(\ref{item:only_one_parallel}).
\begingroup
\small

\setlength{\tabcolsep}{4pt}

\renewcommand{\arraystretch}{1.15}
\setlength{\aboverulesep}{0.7ex}
\setlength{\belowrulesep}{0.7ex}
\setlength{\abovetopsep}{0ex}
\setlength{\belowbottomsep}{0ex}
\setlength{\LTpre}{1.5ex}
\setlength{\LTpost}{1.5ex}
\captionsetup[longtable]{skip=1.5ex}

\begin{longtable}{@{}
  >{\raggedright\arraybackslash}p{0.10\linewidth}
  >{\raggedright\arraybackslash}p{0.53\linewidth}
@{\hspace{1.5em}}
  >{\raggedright\arraybackslash}p{0.32\linewidth}
@{}}
\caption{Five-bar and $P5R$ linkages.}
\label{tab:five-linkage-results}\\
\toprule
\textbf{Type} & \textbf{Conditions and results}
             & \textbf{References}\\
\midrule
\endfirsthead

\caption[]{Five-bar and $P5R$ linkages (continued).}
\\
\toprule
\textbf{Type} & \textbf{Conditions and results}
             & \textbf{References}\\
\midrule
\endhead

\multicolumn{3}{r}{\footnotesize Continued on the next page}\\
\endfoot

\bottomrule
\endlastfoot

\textbf{5R}
& \textbf{Planar.}
  All five $R$-joint axes are parallel.
& \citeP{HSS13Bonds,Karger1998ClassificationO5}.
\\*

& \textbf{Spherical.}
  All five $R$-joint axes pass through a common point.
& \citeP{HSS13Bonds,Karger1998ClassificationO5}.
\\*

& \textbf{Goldberg.}
  The linkage is obtained by combining two Bennett linkages
  with two common joint axes and removing one common joint.
& \citeP{HSS13Bonds,Karger1998ClassificationO5}.
\\
\midrule

\textbf{P4R}
& \textbf{Two parallel pairs.}
  The axes satisfy $h_2\parallel h_3$ and $h_4\parallel h_5$,
  with nonparallel unit directions $u$ and $v$.
  The prismatic direction $p$ satisfies
  $p\parallel u\pm v$ and $d_{45}=p\,d_{23}p^{-1}$.
& \citeP{ALS15};
  Proposition~\ref{prop:divide}, 
  Lemma~\ref{lem:efficient}, and Theorem~\ref{thm:P4R_sufficiency}.
\\*
\addlinespace[1.5ex]

& \textbf{Parallel revolute axes.}
  All four $R$-joint axes are parallel.
& \citeP{ALS15}.
\\
\midrule

\textbf{2P3R}
& The joint order is $PPRRR$ or $PRPRR$.
  All three $R$-joint axes are parallel to a common
  direction $u$.
  If the complex mobility is two, both $P$-joint directions
  are perpendicular to $u$.
  If the complex mobility is one, both $P$-joint directions
  are nonperpendicular to $u$.
& \citeP[Lemma~3]{ALS15} and
  \citeP[Remark~5.11]{GLS23}.
\\
\midrule

\textbf{3P2R}
& The joint order is $PPPRR$ or $PPRPR$.
  Both $R$-joint axes are parallel to a common
  direction $u$.
  If the complex mobility is two and the two $R$-joint axes
  are distinct, all three $P$-joint directions
  are perpendicular to $u$.
  If the complex mobility is one, at least two $P$-joint
  directions are nonperpendicular to $u$.
& \citeP[Lemma~3]{ALS15} and
  \citeP[Remark~5.11]{GLS23}.
\\
\midrule

\textbf{P5R}
& Assume that the $P$-joint $h_1$ moves.
  If no two consecutive $R$-joints have parallel axes,
  then $p_6=\pm p_1p_2p_1^{-1}$.
  If, in addition, $h_6\nparallel h_2$, the direction
  of $h_1$ lies along an angle bisector of the
  directions of $h_6$ and $h_2$.
& Lemma~\ref{lem:necessaey_PRRRRR}.
\\*
\addlinespace[1.5ex]

& If $(h_1,h_2,h_3)$ is a planar $PRR$ subchain,
  $(h_4,h_5,h_6)$ is a spherical $RRR$ subchain, and
  $\dim_{\RR}\operatorname{span}_{\RR}
  \{h_1,\ldots,h_6\}=5$,
  then the real mobility is at least one.
& Lemma~\ref{Lem:P5R_Planar_Spherical}.
\\
\midrule

\textbf{C4R}
& \textbf{Case~(\ref{item:all_parallel}).}
  All five joint axes are parallel.
  The prismatic joint is fixed, and the linkage
  reduces to a planar $5R$ linkage.
& Theorem~\ref{thm:classification_of_CRRRR}.
\\*
\addlinespace[1.5ex]

& \textbf{Case~(\ref{item:3+2}).}
  The axes satisfy $C\parallel h_2\parallel h_3$
  and $h_4\parallel h_5$, with $h_3\nparallel h_4$.
  If $\operatorname{span}_{\RR}\{h_0,\ldots,h_5\}$ has real dimension five, 
  then the real mobility is at least one.
& Theorems~\ref{thm:classification_of_CRRRR}
  and~\ref{thm:Case2_and_Case3_of_CRRRR};
  Example~\ref{ex:C4R_case_ii}.
\\*
\addlinespace[1.5ex]

& \textbf{Case~(\ref{item:2+3}).}
  The axes satisfy $C\parallel h_2$
  and $h_3\parallel h_4\parallel h_5$,
  with $h_2\nparallel h_3$.
  If $\operatorname{span}_{\RR}\{h_0,\ldots,h_5\}$ has real dimension five, 
  then the real mobility is at least one.  
& Theorems~\ref{thm:classification_of_CRRRR}
  and~\ref{thm:Case2_and_Case3_of_CRRRR};
  Example~\ref{ex:C4R_case_iii}.
\\*
\addlinespace[1.5ex]

& \textbf{Case~(\ref{item:only_one_parallel}).}
  After reversing the cyclic order and relabeling,
  $h_2\parallel h_3$ is the unique parallel pair
  of adjacent axes.
  If both $h_0$ and $h_1$ move, then
  $(h_1,h_2,h_3)$ is a planar $PRR$ subchain and
  $(h_4,h_5,h_0)$ is a spherical or Bennett $RRR$ subchain.
  In the planar--spherical case, if $\operatorname{span}_{\RR}\{h_0,\ldots,h_5\}$ has real dimension five,  then the real mobility is at least one. 
  Examples are given for the planar--Bennett arrangement.
& Theorems~\ref{thm:classification_of_CRRRR},
  \ref{thm:CRRRR_Case4_necessary},
  and~\ref{thm:CRRRR_Case4_sufficent_spherical};
  Examples~\ref{ex:crrrr_case4_spherical},
  \ref{ex:crrrr-planar-bennett_1},
  and~\ref{ex:crrrr-planar-bennett_2}.
\\

\end{longtable}
\endgroup

\section*{Acknowledgment}
Zhi-Hong Yang is supported by the National Natural Science Foundation
of China (12201425).

\section*{Declaration of generative AI use}
During the preparation of this work the authors formulated the main results of the paper before using
Codex (OpenAI) to 
assist with language editing, manuscript
organization, reference checking, and the review of mathematical
proofs. During the review, Codex helped identify gaps in some proofs
and suggested additional hypotheses for certain results. It also assisted in deriving the results stated in
Lemma~\ref{lem:efficient} and
Theorem~\ref{thm:CRRRR_Case4_necessary}. Furthermore, Codex 
generated Remark~\ref{rmk:dimension_not_necessary}, showing that the dimension
condition in Theorem~\ref{thm:Case2_and_Case3_of_CRRRR} is not necessary for positive mobility.
The figures were rendered using code written with the assistance of Codex. No AI image-generation tools were used.

The authors reviewed and revised the AI-assisted material
and take full responsibility for the content of the paper.

\nolinenumbers
\bibliographystyle{elsarticle-num}
\bibliography{refs-mmt}

\end{document}